\documentclass[aps,pre,twocolumn,showpacs,amsmath,amssymb,floatfix]{revtex4-2}

\usepackage[hidelinks]{hyperref}
\usepackage{graphicx}
\usepackage{subfig}

\usepackage[export]{adjustbox}
\usepackage{color}
\usepackage[utf8]{inputenc}
\usepackage[T1]{fontenc}
\usepackage{diagbox}
\usepackage{multirow}
\usepackage{bm}
\usepackage{physics}
\usepackage{ragged2e}
\usepackage{placeins}
\usepackage[normalem]{ulem} 
\definecolor{RED}{rgb}{1,0,0} 
\definecolor{BLACK}{rgb}{0,0,0}
\begin{document}

\title{Pore-scale simulations of gravity-driven water infiltration in polydisperse granular media}

\author{Henrique S. Lima$^1$}
\author{Hubert W. Almeida$^2$}
\author{Nuno A.~M. Ara\'{u}jo$^{2,3}$}
\author{Geraldo Cernicchiaro$^{1}$}
\author{Rodrigo C.~V. Coelho$^{1,2}$}
\email{rcvcoelho@cbpf.br}
\affiliation{$^1$Centro Brasileiro de Pesquisas Físicas, Rua Xavier Sigaud 150, 22290-180 Rio de Janeiro, Brazil}
\affiliation{$^2$Centro de F\'{i}sica Te\'{o}rica e Computacional, Faculdade de Ci\^{e}ncias, Universidade de Lisboa, 1749--016 Lisboa, Portugal}
\affiliation{$^3$Departamento de F\'{i}sica, Faculdade de Ci\^{e}ncias, Universidade de Lisboa, 1749--016 Lisboa, Portugal}

\begin{abstract}
Understanding how pore-scale structure affects water infiltration is critical for characterizing hydraulic transport in soils. Here, we use three-dimensional free-surface lattice Boltzmann simulations to investigate gravity-driven water infiltration through controlled packings of spherical grains. We examine the effects of mean grain diameter, grain-size distribution width, and surface tension on the transient flow rate and liquid–gas interface dynamics. The flow-rate transients are accurately described by a bi-exponential model, revealing two characteristic relaxation times. At fixed relative polydispersity, the shorter relaxation time decreases with increasing mean grain diameter when surface tension is included, but remains approximately independent of grain size in its absence. The longer relaxation time increases with mean grain diameter under both conditions, with different scaling exponents, and varies nonmonotonically with distribution width. These results show that transient flow relaxation contains information about grain-size statistics and capillary effects beyond that provided by the late-time flow rate alone. They suggest that time-resolved infiltration measurements may provide a complementary approach to the hydraulic characterization of soil-like granular media.
\end{abstract}


\maketitle

\section{Introduction}

Gravity-driven water infiltration links soil architecture to relevant processes ranging from pore to field scales, including water storage, drainage, crop availability, and groundwater recharge. The hydraulic response emerges from a connected network of pore bodies and constrictions formed by grains, through which a liquid advances while displacing gas and continually reshaping its interface. Soil characterization has long relied on water-retention curves and saturated or unsaturated hydraulic conductivity to summarize this response~\cite{Bear1972DynamicsPorousMedia,Carman1997CERD,Mualem1976WRR,vanGenuchten1980SSSAJ}. These bulk measures are essential; time-resolved infiltration can complement them by revealing how the pore network is accessed as wetting proceeds. Recent developments in permeameter instrumentation have enabled automated and more precise measurements of water flux, facilitating the experimental characterization of soil hydraulic conductivity~\cite{CERNICCHIARO201958}. Pore-scale imaging and modelling provide a route to connect local geometry and interface motion to macroscopic transport~\cite{Blunt2013PoreScaleImaging,Pan2004TwoPhaseLBM}.

The grain-size distribution is a particularly useful structural descriptor because its mean and width encode distinct aspects of a granular medium. The mean diameter sets a characteristic length scale, whereas distribution width and grain arrangement define the pore-size variation, constrictions, flow-path connectivity, and packing fraction. Simulations of mono- and bidisperse sphere packings have shown that particle-size ratio and mixture composition influence both permeability and drag. In particular, while the average drag in bidisperse systems remains close to the monodisperse prediction when an appropriate mean particle diameter is used, the drag experienced by individual particle species depends strongly on their size relative to the mixture average and on the packing fraction~\cite{vanDerHoef2005JFM}. Pore-scale simulations have shown that pore-space heterogeneity and wettability affect imbibition-front propagation and interface roughening, with capillary disorder promoting faster front broadening and the resulting dynamics depending on the orientation of the fracture~\cite{Bakhshian2020ImbibitionScaling, matias2026porositymaterialdisorderdrive}. Grain shape and packing arrangement also influence interface evolution, imbibition rates, and ultimate recovery, with different packing patterns and boundary conditions producing distinct displacement dynamics~\cite{Liu2022GrainPackingImbibition}. Controlled packings therefore offer a mechanistic setting where it is possible to vary grain statistics independently and determine how each impact on the hydraulic response.

Infiltration also carries a characteristic temporal signature. Viscous dissipation, fluid inertia, and capillary pressure jointly govern liquid advance and interface rearrangement within the pore network. The Washburn relation describes capillary-driven advance in an idealized tube~\cite{PhysRev.17.273, 10.1063/5.0228835}; in porous materials, invasion patterns and pore-filling events are organized by the interplay of capillary, viscous, and wetting effects~\cite{Lenormand1988JFM,HoltzmanSegre2015PRL, almeida2026imbibitiondynamicsdissolutiondrivenfluid}. Pore-scale simulations show that heterogeneity and inertia can further alter displacement pathways and two-phase dynamics~\cite{Bakhshian2020ImbibitionScaling,Cheng2023InertialForcedImbibition}. The time-dependent volumetric flow rate, $Q(t)$, provides a system-level readout of these coupled processes. Its relaxation toward late-time flow can be summarized by characteristic times, allowing transient responses to be compared across grain distributions and surface-tension conditions. An important question is whether these temporal signatures distinguish the characteristic grain scale from the width of its distribution.

The lattice Boltzmann method (LBM) enables flow to be resolved in complex pore geometries~\cite{ChenDoolen1998ARFM,AidunClausen2010ARFM,Krger2017,GuoShu2013LBMEngineering,10.1093/oso/9780199592357.001.0001}. Particle-resolved formulations represent solid--fluid interactions~\cite{Ladd1994JFM1,Ladd1994JFM2}, while multiphase extensions capture phase coexistence, interfacial tension, and wetting~\cite{ShanChen1993PRE,ShanChen1994PRE,Swift1995PRL,MartysChen1996PRE}. In the free-surface formulation, liquid hydrodynamics are coupled to interface tracking, with gas pressure and interfacial stresses imposed at the liquid--gas boundary without resolving the bulk gas phase~\cite{Korner2005,THORIMBERT2021101338,PhysRevE.93.043302}. LBM has been applied to two-phase flow and imbibition in porous structures, including reservoir-rock geometries~\cite{Pan2004TwoPhaseLBM,Liu2021SpontaneousImbibitionLBM,Ramstad2010SPEJ, 10.1063/5.0228835, 10.1063/5.0107361}.

Here, we use three-dimensional free-surface LBM simulations to investigate how grain-size statistics influence transient infiltration through controlled packings of spherical grains. We consider two complementary sets of simulations: one in which the mean grain diameter is varied at fixed relative polydispersity, using a truncated Gaussian grain-size distribution, and another in which the distribution width is varied at fixed mean diameter. The effect of surface tension is also examined in the mean-diameter series. The remainder of the paper is organized as follows. Section II describes the numerical method and simulation setup. Section III presents the characterization of the transient flow-rate response and the associated relaxation times, followed by an analysis of their dependence on grain-size statistics and surface tension. Finally, Section IV summarizes the main findings and discusses their implications for the characterization of soil-like granular media and the potential use of time-resolved permeameter measurements.

\section{Model and methods} \label{sec:2}
Motivated by the problem of gravity-driven water infiltration in soils and its relevance to agricultural applications, we simulate liquid flow through the pore space of controlled packings of spherical grains. Our aim is to determine how grain-size statistics influence the transient infiltration dynamics. The liquid is driven by a uniform body force representing gravity, while the role of capillarity is examined by comparing simulations with and without surface tension. We employ a free-surface lattice Boltzmann approach to resolve the liquid density and velocity fields while tracking the evolution of the liquid--gas interface.

The free-surface formulation is mainly grounded in the work reported in~\cite{THORIMBERT2021101338, PhysRevE.93.043302, 10.1063/5.0131159, Korner2005}. We couple a lattice Boltzmann method that resolves the liquid phase hydrodynamics with a volume-of-fluid method for interface tracking. The effect of the gas phase on the liquid motion is accounted for solely through a free-surface boundary condition enforced at the interface, allowing the gas dynamics in the bulk gas volume to be completely discarded. This condition imposes zero shear stress together with a normal stress balance that incorporates the gas pressure along with the Laplace pressure.
  
The porous media are formed by spherical particles whose radii are sampled from a Gaussian distribution centered at $R_0$ with standard deviation $sR_0$, truncated to $R_0(1-s)\leq R\leq R_0(1+s)$. {\color{black}Thus, $\langle D\rangle=2R_0$ and $\sigma_D=s\langle D\rangle$ denote the input mean diameter and standard deviation of the grain-diameter distribution.} The particles are settled under gravity using discrete-element dynamics with Hertz-like contact forces, friction, and damping. The resulting particle configurations are voxelized to define the solid geometry for the fluid simulations.

Periodic boundary conditions are imposed in the $x$ and $y$ directions. The bottom wall and the grain surfaces are treated with halfway bounce-back. At the upper boundary, $z=L_z-1$, the density is fixed at {\color{black}the reference liquid density} and the horizontal velocity components are set to zero; the vertical velocity and non-equilibrium populations are extrapolated from the adjacent plane. The initial condition consists of a liquid reservoir{\color{black}, which occupies the top $0.757\,\mathrm{mm}$ of the domain,} above the gas-filled pore space, with interface cells at liquid--gas contacts. {\color{black}The lattice spacing is $\Delta x=63.1\,\mu\mathrm{m}$, and the time step is $\Delta t=5.68\times10^{-6}\,\mathrm{s}$.} A uniform body force acts in the negative $z$ direction, with {\color{black}$g_z\simeq-9.8\,\mathrm{m\,s^{-2}}$}. When surface tension is included, its coefficient is {\color{black}$\gamma\simeq7.8\,\mathrm{mN\,m^{-1}}$}, and the equilibrium contact angle is $\theta=30^\circ$. {\color{black}The relaxation time is $\tau_f=0.58\,\Delta t$, which gives a kinematic viscosity $\nu\simeq1.9\times10^{-5}\,\mathrm{m^2\,s^{-1}}$. These values follow from $\Delta x$ and $\Delta t$ for a liquid density $\rho=10^3\,\mathrm{kg\,m^{-3}}$.} {\color{black}Simulations without surface tension use the same parameters with $\gamma=0$.} {\color{black}These parameters reproduce the gravitational acceleration, but not the viscosity and surface tension of water, since only two scales, $\Delta x$ and $\Delta t$, are available for the conversion and $\tau_f$ is restricted by numerical stability~\cite{Krger2017}. Thus, we characterize the flow by dimensionless numbers. The Bond number, $\mathrm{Bo}=\rho g\langle D\rangle^2/\gamma$, which compares gravitational and capillary forces on the grain scale~\cite{Meheust2002}, ranges from $0.39$ to $2.0$; for water, the same values correspond to grains between $1.7$ and $3.8\,\mathrm{mm}$. The Reynolds number is of order $10^{-2}$, as shown below.}

\subsection{Lattice Boltzmann method} \label{sec:2-LBM}
Lattice Boltzmann methods~\cite{Krger2017, 10.1093/oso/9780199592357.001.0001} constitute a class of computational fluid dynamics techniques rooted in kinetic theory. Rather than directly solving macroscopic continuum equations, they resolve the macroscopic liquid flow by evolving a set of particle distribution functions on a discrete lattice.

The present study adopts a D3Q19 lattice, which comprises a three-dimensional Cartesian lattice endowed with a set of 19 velocity vectors $\bm{c}_i, i \in \{0, 1, ..., 18\}$. At every lattice node, nineteen {\color{black}distribution functions} $f_i$ are stored, each associated with one of these velocities. Their time evolution is governed by the discretized Boltzmann equation,
\begin{equation}
    f_i(\textbf{x} + \bm{c}_i \Delta t, t + \Delta t) = f_i(\textbf{x}, t) + \left( \pdv{f}{t} \right)_\text{coll} \, ,
\end{equation}
where the collision operator $\left( \partial f / \partial t \right)_\text{coll}$ is approximated by the BGK operator~\cite{bgk1954collision},
\begin{equation}
    \left( \pdv{f}{t} \right)_\text{coll} = - \frac{f_i(\textbf{x}, t) - f_i^\text{eq}({\color{black}\rho}, \bm u)}{\tau_f} \, ,
\end{equation}
which drives the populations $f_i$ toward a local equilibrium distribution $f^{eq}$ over a characteristic relaxation time~$\tau_f$. The equilibrium populations are given by
\begin{equation}
    f^{\text{eq}}_i = w_i \rho \left[ 1 + \frac{\mathbf{c}_i \cdot \mathbf{u}}{c_s^2} - \frac{u^2}{2 c_s^2} + \frac{(\mathbf{c}_i \cdot \mathbf{u})^2}{2 c_s^4} \right] ,
    \label{eq:equilibrium}
\end{equation}
where the weights $w_i$ are fixed by the chosen velocity discretization. The liquid's macroscopic density $\rho$ and velocity $\textbf{u}$ are recovered from the zeroth and first moments of the distribution function,
\begin{equation}
    \rho = \sum_i f_i, \quad \textbf{u} = \frac{1}{\rho} \sum_i \bm{c}_i f_i {\color{black}\,+\,\frac{\bm g\,\Delta t}{2}}.
\end{equation}
{\color{black}where $\bm g=(0,0,g_z)$ is the body-force acceleration, which is incorporated into the collision step through the forcing scheme of Guo \textit{et al.}~\cite{Guo2002Forcing}.} The kinematic viscosity of the liquid is related to the relaxation constant~$\tau_f$ and the lattice speed of sound~$c_s$ as
\begin{equation}
    \nu = c_s^2 \left( \tau_f - \frac{\Delta t}{2} \right).
\end{equation}
{\color{black}In the macroscopic limit, the lattice Boltzmann dynamics recovers the incompressible Navier--Stokes equations,
\begin{equation}
    \rho\left(\pdv{\bm u}{t}+\bm u\cdot\nabla\bm u\right)=-\nabla p+\rho\nu\nabla^2\bm u+\rho\bm g,
    \label{eq:NS}
\end{equation}
where $p=c_s^2\rho$ is the pressure. Based on the superficial velocity $U=Q/A$, where $A$ is the cross-sectional area of the domain, the Reynolds number $\mathrm{Re}=U\langle D\rangle/\nu$ is of order $10^{-2}$ or smaller in the present simulations. Therefore, the advective term is negligible and the flow in the pores is in the Stokes regime~\cite{Batchelor1967}.}

\subsection{Free-surface lattice Boltzmann method} \label{sec:2-FSLBM}
The free-surface lattice Boltzmann method is designed to capture the interface separating two immiscible fluids that exhibit high density and viscosity ratios. Under these conditions, the gas phase dynamics may be omitted entirely, as the influence it has on the liquid is fully captured by a free-surface boundary condition that enforces zero shear stress and a normal stress balance incorporating the local gas pressure.

Interface tracking is performed with a volume-of-fluid (VOF) scheme. In addition to the standard LBM fields, two additional fields are stored: the fill level $\varphi(\bm x, t)$ and the mass $m(\bm x, t)$. These two fields are related through the local liquid density,
\begin{equation}
    \varphi(\bm x, t) = \frac{m(\bm x, t)}{\rho(\bm x, t)}.
    \label{eq:fill_level}
\end{equation}

Cells are classified according to their fill level: gas cells satisfy $\varphi = 0$, liquid cells satisfy $\varphi = 1$, and interface cells occupy the intermediate range ${0 < \varphi < 1}$. Gas cells are discarded because they do not influence the remainder of the system. Liquid cells evolve under the conventional LBM approach, whereas interface cells enforce the free-surface boundary condition. The latter is implemented by reconstructing the missing populations that would have streamed from gas cells to the interface cells:
\begin{align}
    f_I^{out}(\bm x + \bm{c}_i \Delta t, t) = &f_i^{eq}(\rho_G, \bm u) + f_I^{eq}(\rho_G, \bm u) \nonumber \\ &- f_i^{out}(\bm x, t),
\end{align}
where $f_I^{out}$ is the post-collision missing population, $I$ denotes the opposite direction of $i$, and $\rho_G$ and $\bm u$ are the gas density and the macroscopic velocity in the interface cell, respectively.

In elementary formulations, the interfacial gas density is fixed at {\color{black}the reference density}, corresponding to atmospheric pressure and the absence of surface tension. In the present model, the gas pressure incorporates both a volume pressure~$p_V$, arising from bubble contraction or expansion, and a local Laplace contribution~$p_L$, resulting from the surface tension of the liquid,
\begin{equation}
    p_G(\bm x, t) = p_V(t) + p_L(\bm x, t).
\end{equation}
The corresponding gas density follows from the equation of state,
\begin{equation}
    \rho_G = \frac{p_G}{c_s^2}.
\end{equation}

Every system studied in the present work was considered to be at atmospheric pressure, so the volume term $\rho_V = p_V / c_s^2$ is fixed at {\color{black}the reference density}. The Laplace term is evaluated from
\begin{equation}
    p_L(\bm x, t) = 2 \gamma \kappa(\bm x, t),
\end{equation}
where $\gamma$ is the surface tension and $\kappa$ is the local interfacial curvature. The interface normal is obtained from the gradient of the fill level field{\color{black}, smoothed with a compact kernel}, $\bm n = \nabla \varphi$ (implementation details are given in~\cite{PhysRevE.93.043302}), and the interfacial curvature is then approximated by the divergence of the unit normal, $\kappa = -\nabla \cdot \hat{\bm n}$. Both the gradient and the divergence are discretized using lattice differential operators~\cite{Ramadugu_2013}. Wetting is prescribed by the equilibrium contact angle~$\theta$, which reorients the unit normal at the solid nodes adjacent to the interface~\cite{PhysRevE.93.043302}.

\begin{figure*}[t]
    \centering
    \includegraphics[width=0.72\linewidth]{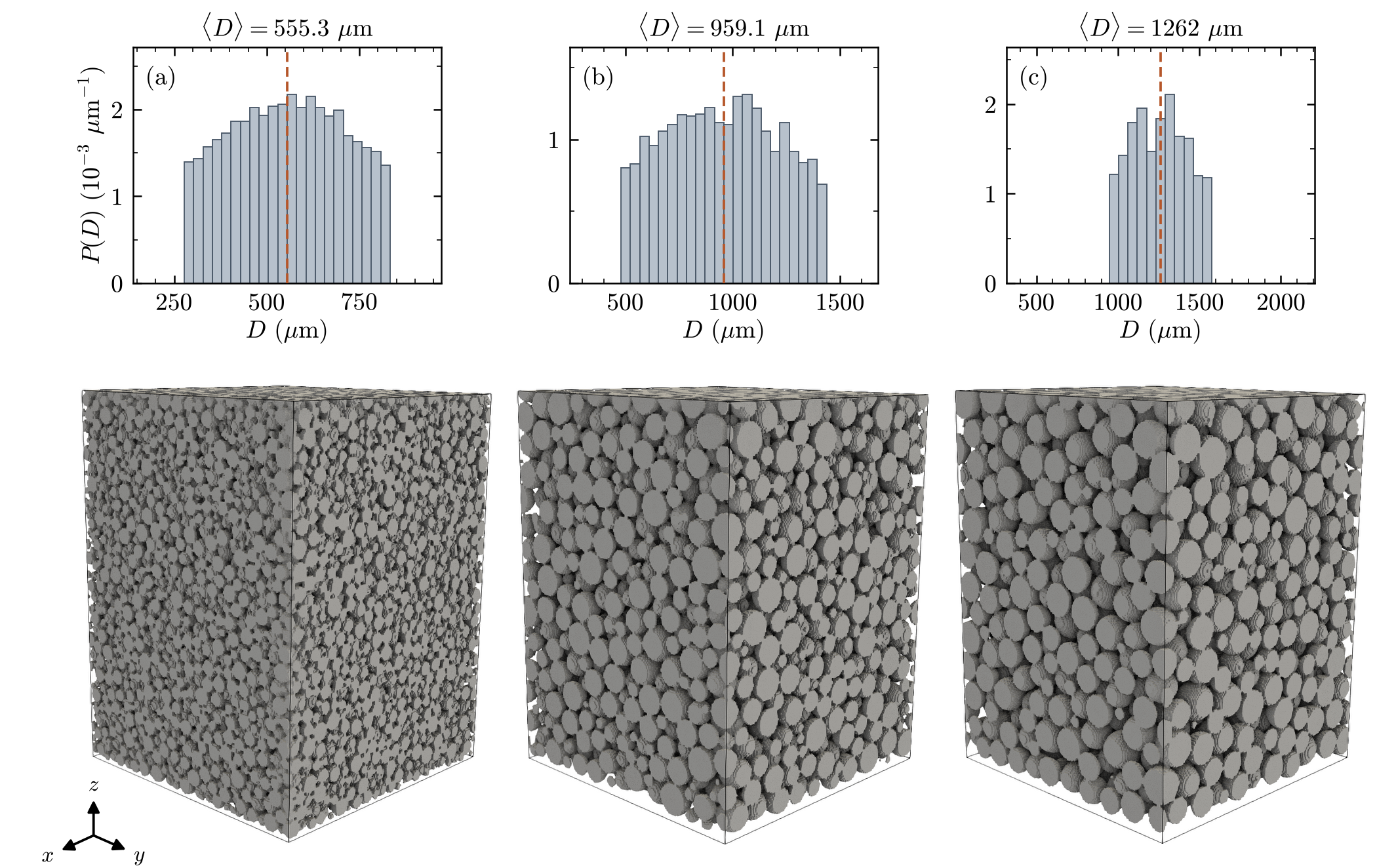}
    \caption{\justifying Representative three-dimensional configurations of the porous media composed of polydisperse spherical grains used in the simulations. From left to right, the mean grain diameters are $\langle D\rangle=${\color{black}$555.3\,\mu\mathrm{m}$, $959.1\,\mu\mathrm{m}$, and $1262\,\mu\mathrm{m}$}. In all cases, the standard deviation of the grain-diameter distribution is fixed at $\sigma_D=0.5\langle D\rangle$, keeping the relative polydispersity constant as the mean grain size varies. {\color{black}Top: probability density of the diameters of the grains within the simulation domain; dashed lines mark the input value of $\langle D\rangle$. Bottom:} Gray spheres represent the solid grains, while the spaces between them form the pore space available for fluid flow. {\color{black}Periodic boundary conditions are applied in the $x$ and $y$ directions. The arrows in the first panel indicate the coordinate axes; gravity acts in the $-z$ direction.}}
    \label{figMEANDFIXED}
\end{figure*}

After reconstruction of the missing populations, the distribution functions are streamed in the regular lattice Boltzmann manner, and the mass contained in each cell is accordingly updated,
\begin{align}
    &m(\bm x, t + \Delta t) = m(\bm x, t) + \sum_{i=0}^{\color{black}18} \Delta m_i(\bm x, t + \Delta t),\\
    &\Delta m_i(\bm x, t + \Delta t) = \frac{\varphi(\bm x) + \varphi(\bm x + \bm{c}_i \Delta t)}{2} \Delta f_i,
\end{align}
where changes in mass $\Delta m_i$ are a function of changes in populations $\Delta f_i$,
\begin{equation}
    \Delta f_i = f_I(\bm x, t) - f_i(\bm x + \bm{c}_i \Delta t, t).
\end{equation}

The fill level field is recomputed following equation~\eqref{eq:fill_level}. Interface cells whose fill level exceeds ${1 + \epsilon}$ are converted to liquid cells, while those falling below $-\epsilon$ become gas cells. The threshold $\epsilon = 10^{-2}$ prevents quick oscillatory cell reclassification. After these primary conversions, additional reclassifications are performed to maintain a continuous interface layer that fully separates the liquid and gas phases. {\color{black}When} an interface cell is converted to a gas or liquid cell, the fill level is reset to either {\color{black}${\varphi = 0}$} or {\color{black}${\varphi = 1}$}, respectively. To ensure global mass conservation, any surplus or deficit of mass in the modified cells is redistributed among neighboring interface cells.

\begin{figure}[tb]
    \centering
    \includegraphics[width=0.95\columnwidth]{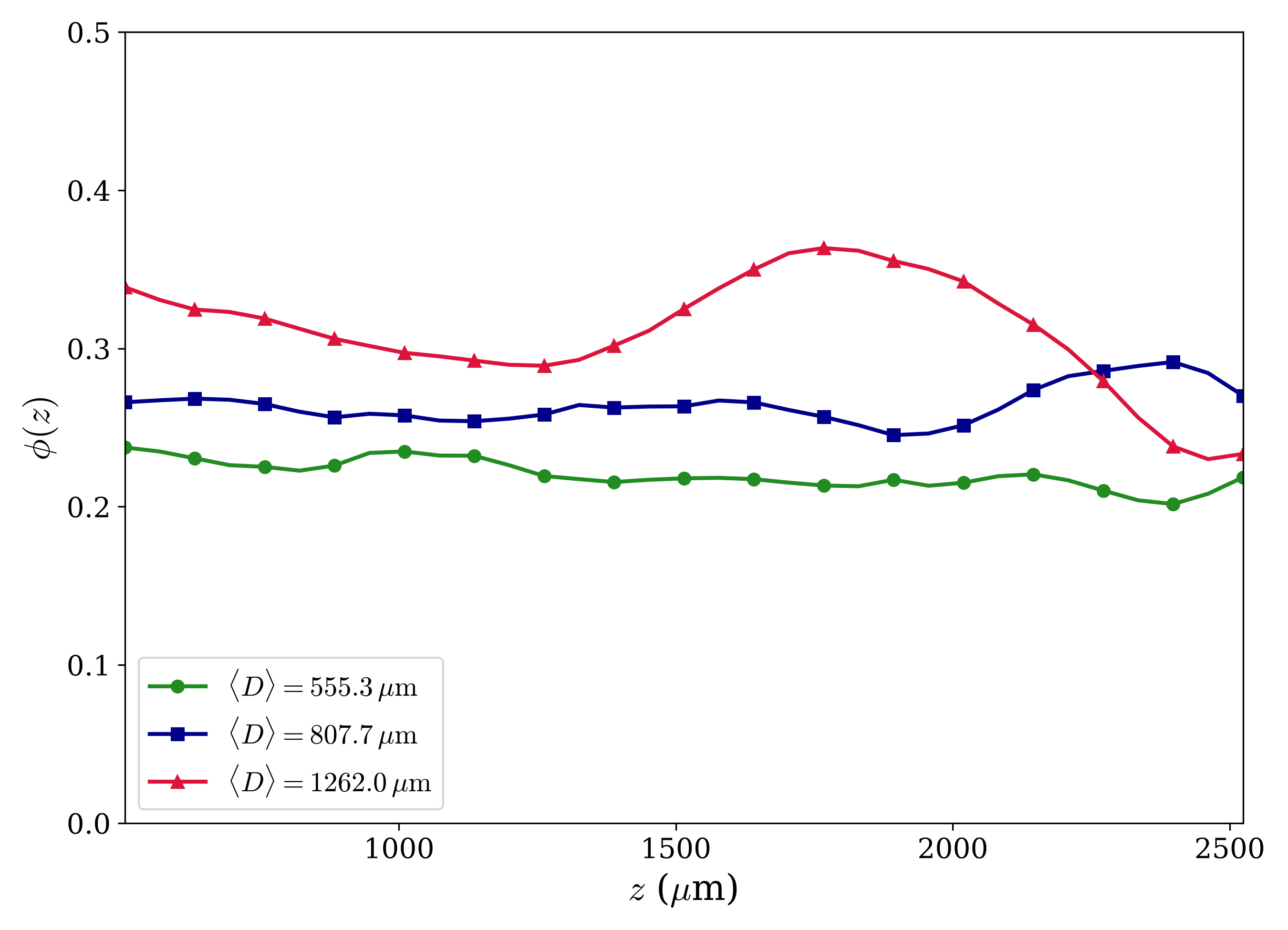}
    \caption{ \justifying Local porosity $\phi(z)$ as a function of the vertical coordinate $z$ for grain packings with mean diameters $\langle D\rangle=${\color{black}$555.3\,\mu\mathrm{m}$ (green circles), $807.7\,\mu\mathrm{m}$ (blue squares), and $1262\,\mu\mathrm{m}$} (red triangles). Lines are guides to the eye. The profiles illustrate the variation of pore space with height; among the configurations shown, the packing with the largest grains exhibits the strongest variation in local porosity.}
    \label{fig:local-porosity}
\end{figure}


\begin{figure*}[t]
    \centering
    \includegraphics[width=0.72\linewidth]{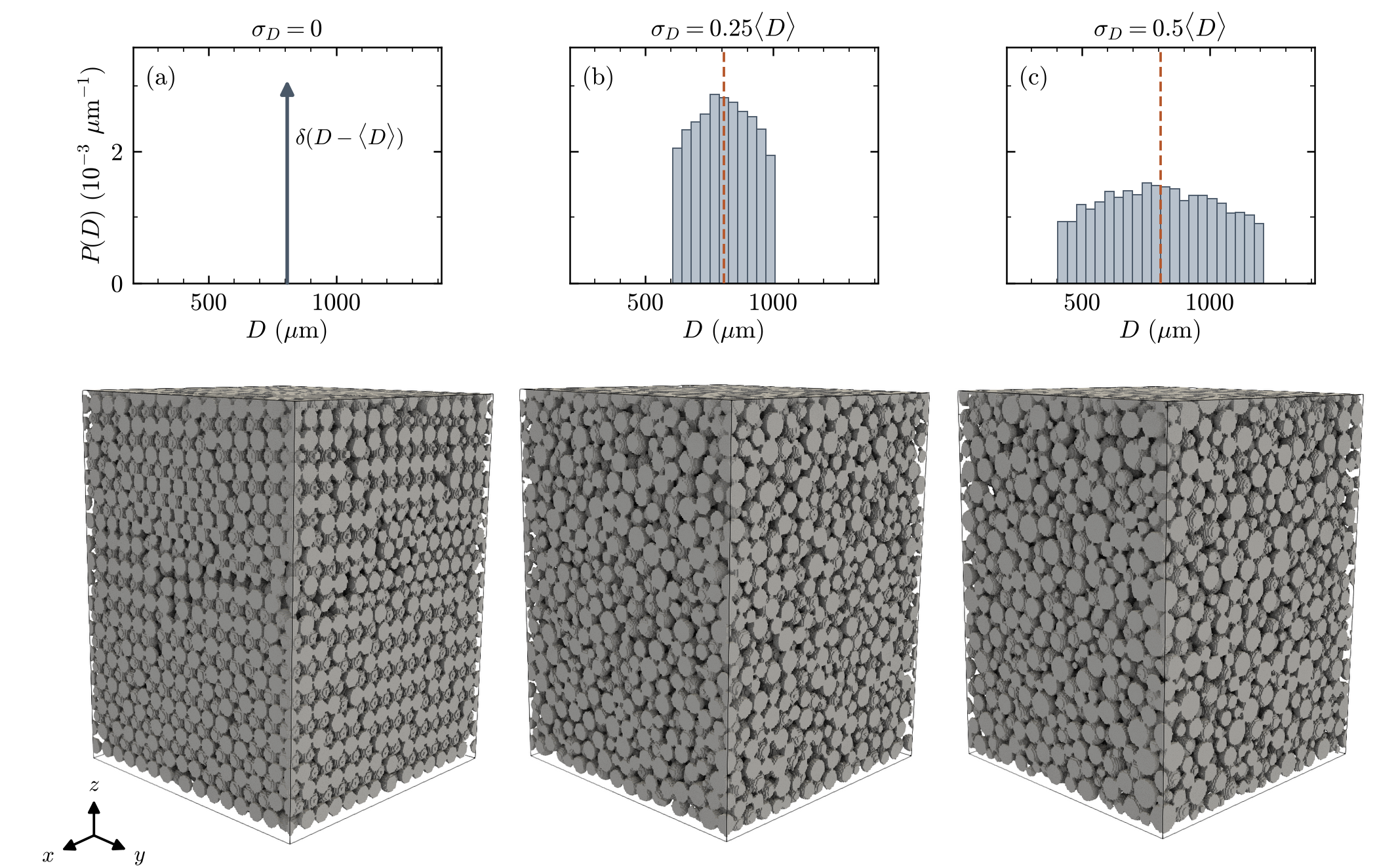}
    \caption{\justifying Representative three-dimensional configurations of the porous media composed of spherical grains with a fixed mean diameter $\langle D\rangle={\color{black}807.7\,\mu\mathrm{m}}$. From left to right, the standard deviation of the grain-diameter distribution is $\sigma_D=0$, $\sigma_D=0.25\langle D\rangle$, and $\sigma_D=0.5\langle D\rangle$, respectively. These configurations illustrate increasing grain-size polydispersity, starting from a monodisperse packing in the left panel. {\color{black}Top: probability density of the grain diameters within the simulation domain; the arrow represents the delta distribution of the monodisperse packing, and dashed lines mark the input value of $\langle D\rangle$. Periodic boundary conditions are applied in the $x$ and $y$ directions. The arrows in the first panel indicate the coordinate axes; gravity acts in the $-z$ direction.}}
    \label{figSTDFIXED}
\end{figure*}

\subsection{Flow and mean-square-displacement analysis}

Flow-rate transients were fitted by nonlinear least squares to single- and bi-exponential models over \(0.0199\leq t\leq0.568\,\mathrm{s}\). These models provide a compact description of the relaxation of the flow rate toward its late-time value and allow us to assess whether a single characteristic time is sufficient to capture the transient response or whether two distinct timescales are needed. The late-time flow rate was fixed as the offset to reduce the number of free fitting parameters and focus the fit on the transient evolution, namely
\begin{equation}
    Q(t)=Q_\infty+A\,e^{-t/\tau}
    \label{eq:single}
\end{equation}
and
\begin{equation}
    Q(t)=Q_\infty+A_1\,e^{-t/\tau_1}+A_2\,e^{-t/\tau_2},
    \label{eq:biexp}
\end{equation}
where \(Q_\infty\) is the late-time flow rate, \(A\), \(A_1\), and \(A_2\) are amplitudes, and \(\tau\), \(\tau_1\), and \(\tau_2\) are characteristic times. The single-exponential model represents relaxation governed by one characteristic timescale, whereas the bi-exponential model allows for contributions evolving over two distinct timescales. The flow rate was computed at the top boundary, \(z=L_z-1\), as the sum of the vertical velocity over the liquid nodes of that plane. The two fitted times were ordered from shorter to longer, so that \(\tau_1<\tau_2\). For each grain-size condition, their means and standard deviations were calculated across realizations. Power-law trends with mean grain diameter were obtained by linear regression in log--log coordinates; trends with distribution width were summarized by a linear fit for the shorter time and a quadratic fit for the longer time. The late-time flow rate was estimated by averaging the values recorded every \(0.568\,\mathrm{ms}\) for \(0.511\leq t\leq0.568\,\mathrm{s}\) and then across realizations; with surface tension, its dependence on grain diameter was fitted separately below and above \(807.7\,\mu\mathrm{m}\). For the series at fixed \(\langle D\rangle\), \(Q_\infty\) was set to the median of the last \(5\%\) of the flow-rate record, and the bi-exponential fit was initialized by fitting the slow and fast terms separately.

{\color{black}The mean-square displacement was computed from the heights $h_i=z_i+\varphi_i$ of the interface cells as $\mathrm{MSD}(t)=\langle(h_i-\bar h_0)^2\rangle$, where $\bar h_0$ is the mean height of the interface at $t=0$. Thus, it includes both the displacement of the mean interface height and the spread of the interface.} Mean-square-displacement data were averaged pointwise across realizations for each grain diameter and converted to physical units. Scaling exponents were obtained by linear regression in log--log coordinates over {\color{black}$0.568$--$5.68\,\mathrm{ms}$ and $0.0114$--$0.341\,\mathrm{s}$}. The exponent from the latter interval was evaluated across the 16 simulated grain diameters. The computational grid comprises $256\times256\times64$ {\color{black}nodes}{\color{black}. The computational domain was shortened in the $z$ direction relative to the configuration shown for illustration to reduce computational costs.} {\color{black}This simplification does not affect the analysis: for all grain diameters, the mean interface height remains at least $0.6\,\mathrm{mm}$ above the bottom wall up to the end of the simulations, and the interface stays well above the wall within the interval used for the MSD fits.} {\color{black}With the lattice spacing and time step given above}, this corresponds to a nominal domain size of {\color{black}$16.154\times16.154\times4.038\,\mathrm{mm}^3$}; these scales were used to convert lengths, times, flow rates, and mean-square displacements to physical units. {\color{black}The code was written in CUDA C and runs on a single NVIDIA RTX A5000 graphics processing unit (GPU) with $24\,\mathrm{GB}$ of memory. Each simulation, which covers $0.568\,\mathrm{s}$ of physical time, takes between approximately $5$ and $7\,\mathrm{min}$, depending on the mean grain diameter, which corresponds to $1.0$--$1.5\times10^{3}$ million lattice-node updates per second (MLUPS).}



\begin{figure*}[t]
    \centering
    \includegraphics[width=0.24\linewidth]{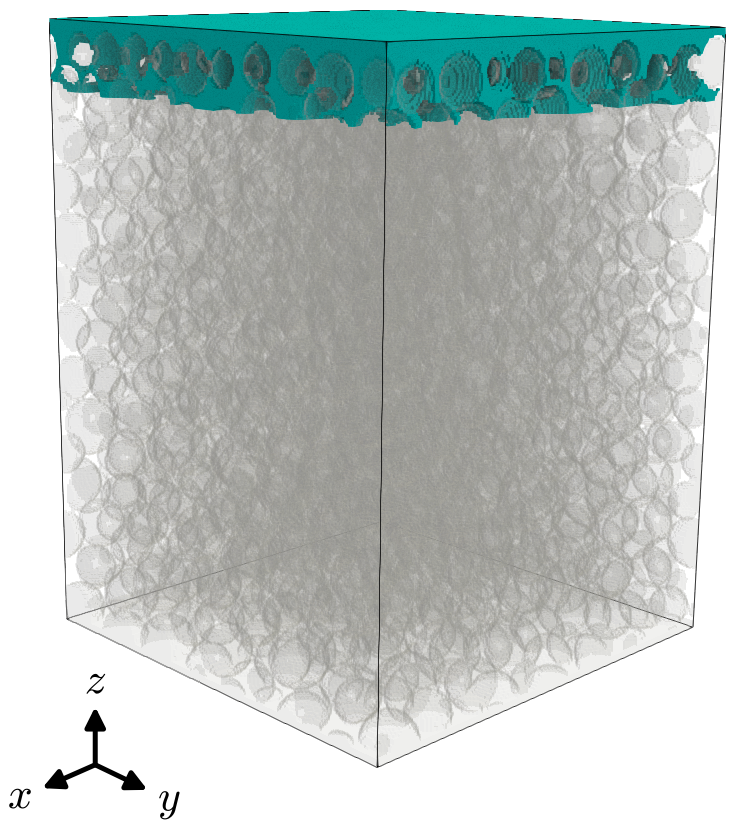}
    \includegraphics[width=0.24\linewidth]{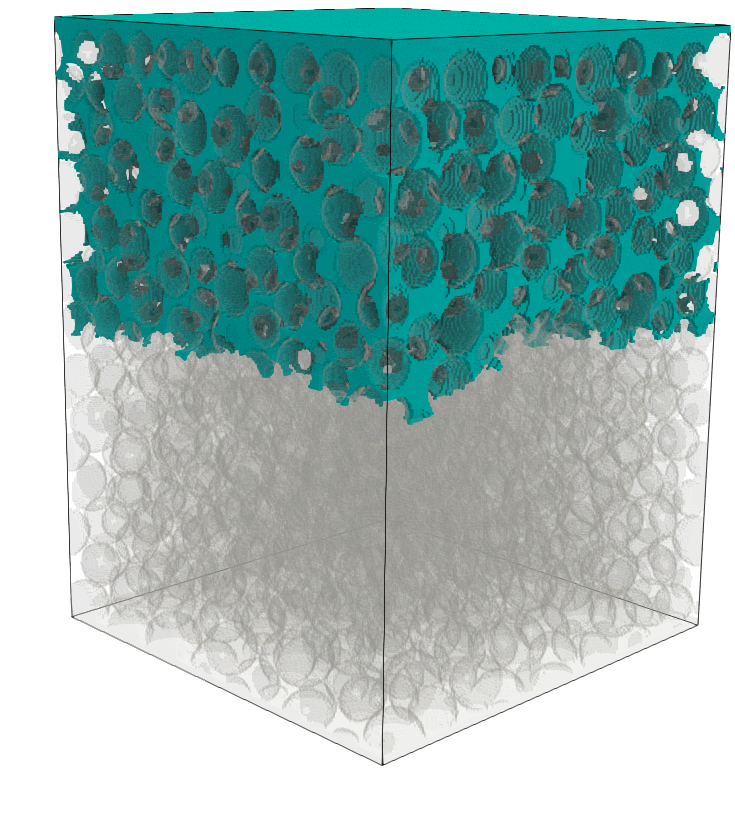}
    \includegraphics[width=0.24\linewidth]{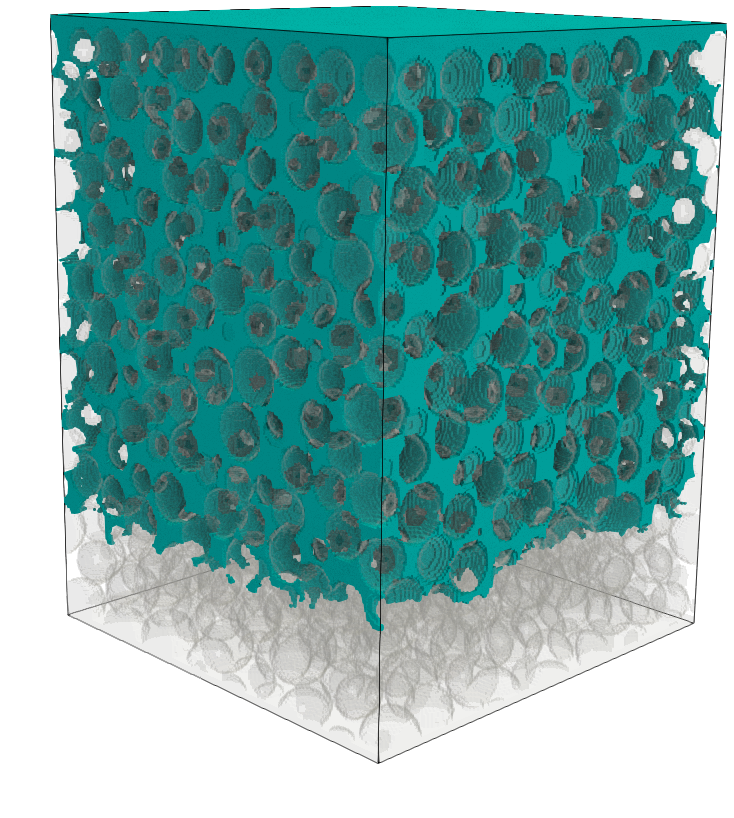}
    \caption{\justifying Snapshots of liquid infiltration through a porous medium composed of polydisperse spherical grains with mean diameter $\langle D\rangle={\color{black}1262\,\mu\mathrm{m}}$ (the largest one in Fig.~\ref{figMEANDFIXED}). From left to right, the snapshots correspond to $t=0\,\mathrm{s}$, {\color{black}$t=0.125\,\mathrm{s}$, and $t=0.341\,\mathrm{s}$}, respectively. The turquoise regions represent the liquid phase, while the translucent gray spheres show the solid grains. The sequence illustrates the advance of the liquid through the pore space. {\color{black}Only a thin liquid layer lies above the porous medium: the liquid is driven by the uniform body force and fed through the top boundary, where the density, and hence the pressure, is fixed. Periodic boundary conditions are applied in the $x$ and $y$ directions. The arrows in the first panel indicate the coordinate axes.}}
    \label{figflow}
\end{figure*}

\section{Results} \label{sec:3}

We first characterize the porous structures and the overall infiltration dynamics. We then analyze the temporal evolution of the volumetric flow rate and identify the characteristic relaxation times, examining their dependence on mean grain diameter, distribution width, and surface tension. Finally, we investigate the late-time flow rate and the mean-square displacement of the liquid–gas interface to provide complementary descriptions of the hydraulic response and interface dynamics.

\subsection{{\color{black}Porous media}}
{\color{black}Figures~\ref{figMEANDFIXED} and~\ref{figSTDFIXED} show representative porous media in a domain of {\color{black}$12.115\,\mathrm{mm}\times12.115\,\mathrm{mm}\times16.154\,\mathrm{mm}$}, discretized with a spatial resolution of {\color{black}$63.1\,\mu\mathrm{m}$}. The upper panels show the distributions of the diameters of the grains that compose each packing. In Fig.~\ref{figMEANDFIXED}, the mean grain diameter increases at fixed relative polydispersity, whereas in Fig.~\ref{figSTDFIXED} the distribution broadens at fixed mean diameter, starting from a monodisperse packing. }

{\color{black}Moreover,} Fig.~\ref{fig:local-porosity} compares $\phi(z)$ for three mean grain diameters. {\color{black}The local porosity $\phi(z)$ is computed as the fraction of pore voxels in the horizontal plane at height $z$.} The profiles are more uniform through much of the interior and show stronger spatial variation near the confining boundaries, consistent with boundary-induced layering in the settled packings. The largest-grain case has the strongest variation among those shown. This comparison makes clear that the mean grain diameter alone does not imply a spatially uniform pore structure: local porosity varies with height, and the magnitude of that variation depends on the packing. Such heterogeneity provides structural context for the transient and late-time responses {\color{black}discussed below}, although these three profiles alone do not establish a direct quantitative relation between local porosity and either relaxation time or flow rate.


\begin{figure}[t]
    \centering
    \includegraphics[width=1\columnwidth]{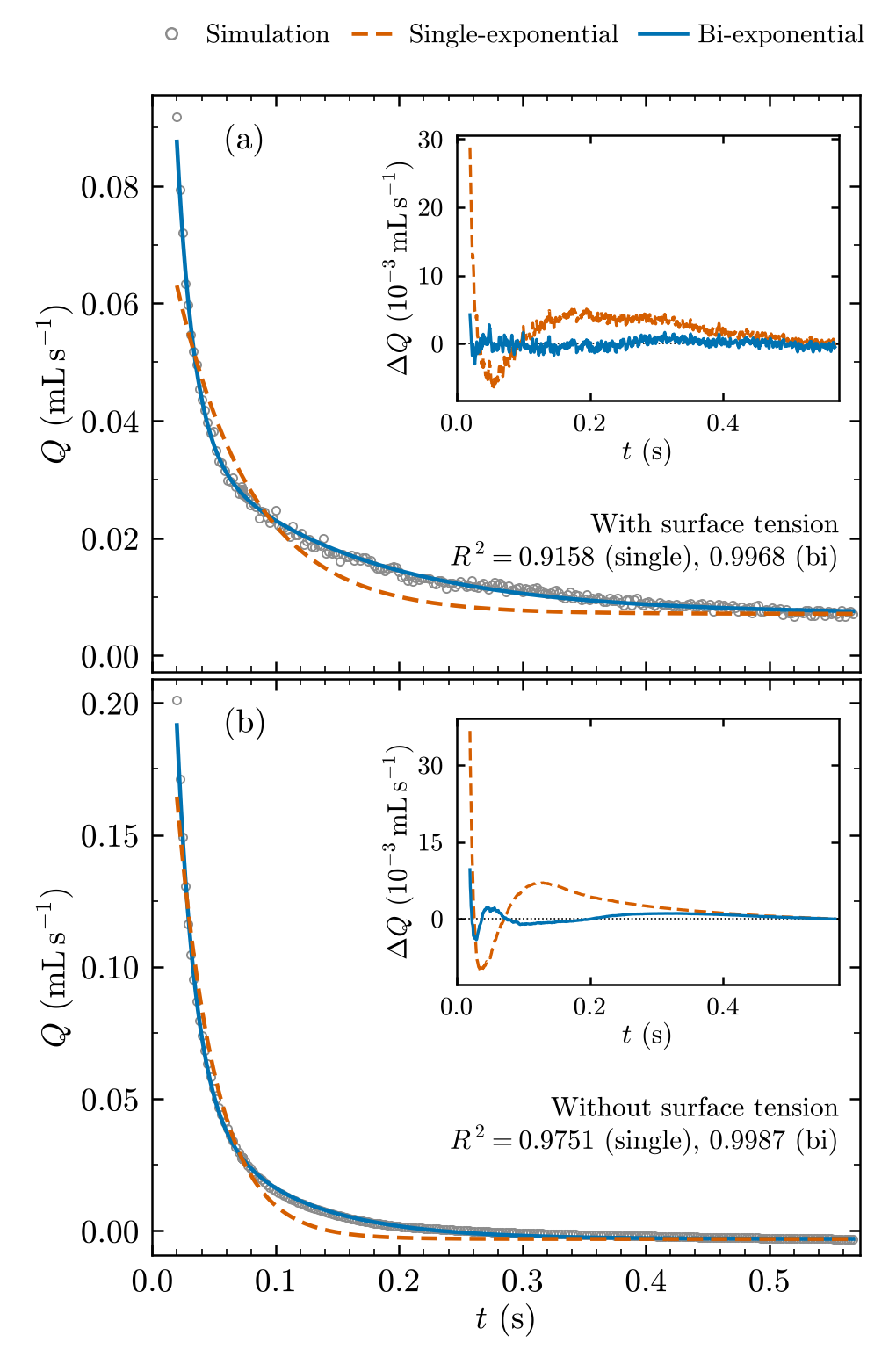}
        \caption{\justifying Comparison of single- and bi-exponential fits to the simulated flow rate $Q(t)$ for $\langle D\rangle = {\color{black}555.3\,\mu\mathrm{m}}$ in {\color{black}one realization: (a) with surface tension and (b) without surface tension. Open circles denote simulation data}, while dashed and solid curves represent the single- and bi-exponential models{\color{black}, Eqs.~\eqref{eq:single} and~\eqref{eq:biexp}}, respectively. Both models were fitted over the same time interval, {\color{black}$0.0199\leq t\leq0.568\,\mathrm{s}$}, with {\color{black}$Q_\infty$} fixed at its recorded value at {\color{black}$t=0.568\,\mathrm{s}$}. {\color{black}The insets show the residuals $\Delta Q=Q-Q_\mathrm{fit}$ for both models.}}
    \label{fig:fit-comparison}
\end{figure}

\begin{figure*}[t]
    \centering
    \includegraphics[width=0.78\linewidth]{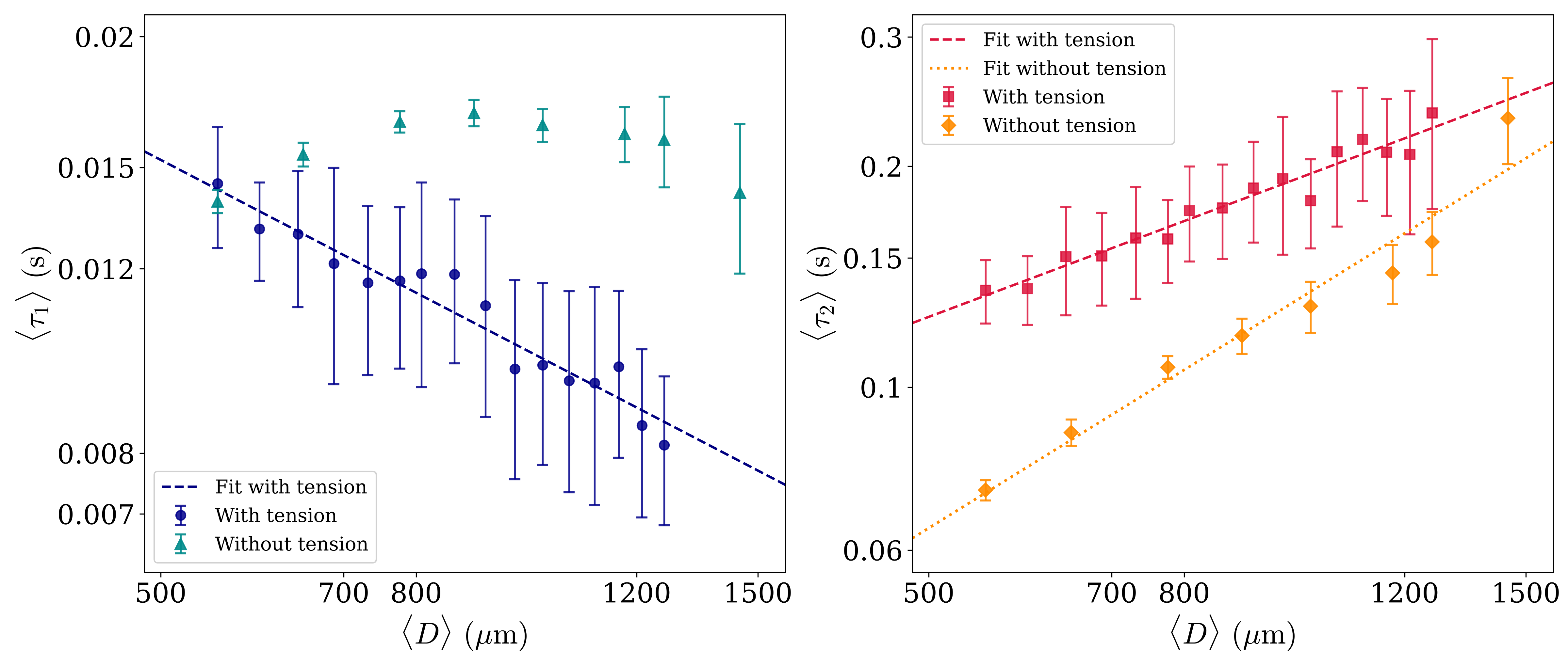}
    \caption{\justifying Mean characteristic relaxation times obtained from bi-exponential fits to $Q(t)$: $\langle\tau_1\rangle$ (left) and $\langle\tau_2\rangle$ (right), plotted against the mean grain diameter $\langle D\rangle$ on logarithmic axes. The relative polydispersity is fixed at $\sigma_D/\langle D\rangle=0.5$. The points represent averages over realizations, while dashed and dotted lines indicate the fitted relations. The fits with surface tension are {\color{black}$\langle\tau_1\rangle=(0.729\,\mathrm{s})\,\langle D\rangle^{\alpha_1}$}, with $\alpha_1=-0.622\pm0.045$ ($R^2=0.93$), and {\color{black}$\langle\tau_2\rangle=(2.34\times10^{-3}\,\mathrm{s})\,\langle D\rangle^{\alpha_2}$}, with $\alpha_2=0.64\pm0.04$ ($R^2=0.95$). Without surface tension, $\langle\tau_1\rangle$ is approximately independent of $\langle D\rangle$ over the range shown, while {\color{black}$\langle\tau_2\rangle=(9.1\times10^{-5}\,\mathrm{s})\,\langle D\rangle^{\alpha_2}$}, with $\alpha_2=1.06\pm0.10$ ($R^2=0.95$). {\color{black}In these relations, $\langle D\rangle$ is expressed in micrometers.}}
    \label{fig:times-vs-diameter}
\end{figure*}

\subsection{{\color{black}Infiltration and flow relaxation}}
{\color{black} The flow-rate curves exhibit a characteristic decay during infiltration, starting from a relatively high value and progressively approaching a lower late-time value. This behavior reflects the increasing hydraulic resistance encountered as the liquid advances through the initially gas-filled pore space. At early times, the liquid enters the porous medium through relatively short flow paths. As infiltration proceeds, the wetted region expands and the liquid must travel through an increasingly extended network of pores and constrictions, increasing viscous dissipation and reducing the volumetric flow rate. Eventually, the flow approaches a late-time regime in which the rate of liquid supply and the hydraulic resistance become approximately balanced. Thus, the decrease in \(Q(t)\) results from the progressive development of the flow through the porous structure.

The relaxation toward this late-time regime is not described by a single characteristic timescale. The flow-rate curves display a relatively rapid initial decrease followed by a more gradual relaxation, suggesting contributions evolving over distinct timescales. To quantify this behavior, we compare single- and bi-exponential descriptions of the flow-rate transients. The latter captures the two-stage relaxation more accurately, allowing us to define a shorter characteristic time, \(\tau_1\), and a longer one, \(\tau_2\). These times provide empirical measures of the different stages of flow relaxation and allow us to investigate how the characteristic grain size, distribution width, and surface tension influence the transient response.

Figure~\ref{figflow} illustrates the infiltration process in one of the porous media considered in this study. Initially, a liquid layer {\color{black}$0.757\,\mathrm{mm}$ thick} is placed above the porous medium, and infiltration is driven by gravity and facilitated by the hydrophilic nature of the grains, characterized by a contact angle of {\color{black}$\theta=30^\circ$}.}

\begin{figure*}[t]
    \centering
    \includegraphics[width=0.78\linewidth]{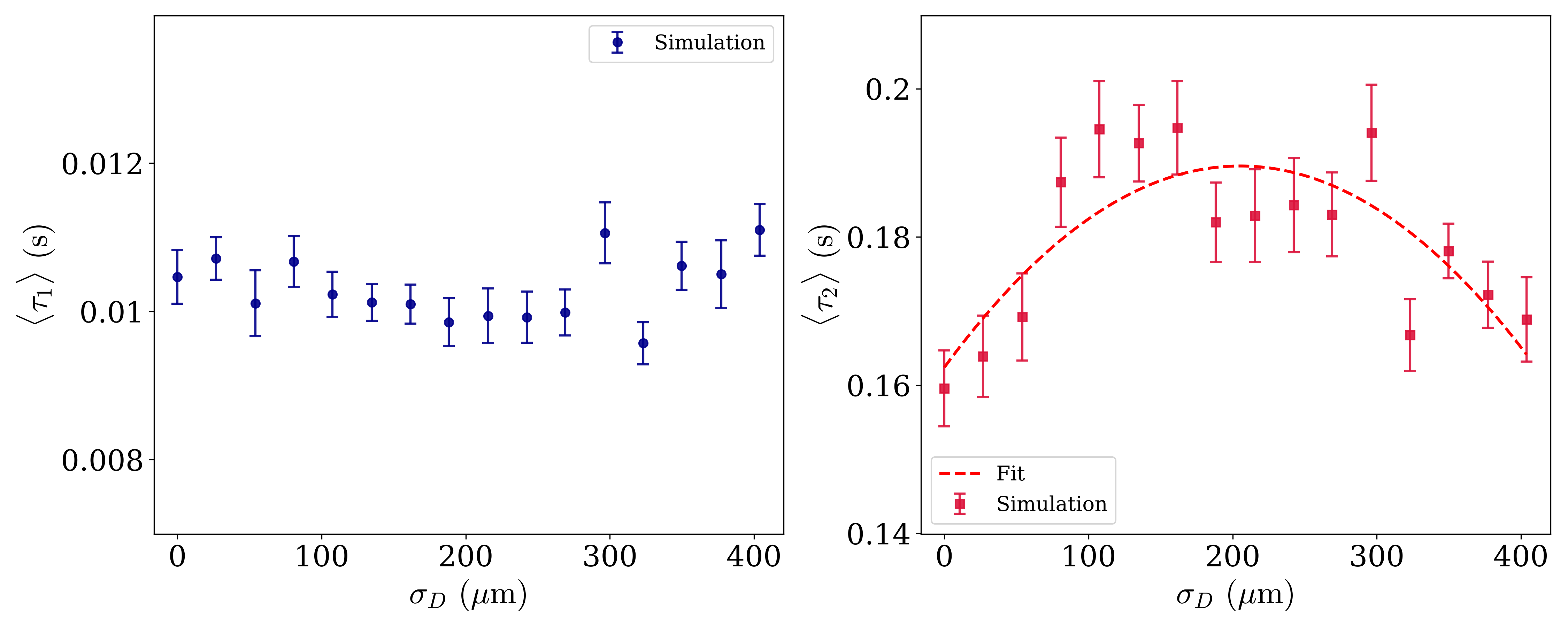}
    \caption{\justifying Dependence of the mean characteristic relaxation times $\langle\tau_1\rangle$ {\color{black}(left)} and $\langle\tau_2\rangle$ {\color{black}(right)} on the standard deviation $\sigma_D$ of the grain-diameter distribution, with surface tension included and the mean grain diameter fixed at $\langle D\rangle={\color{black}807.7\,\mu\mathrm{m}}$. Both panels use linear axes, and symbols represent averages over realizations. The shorter relaxation time exhibits a weak dependence on $\sigma_D$, whereas the longer relaxation time shows a nonmonotonic dependence. The dashed curve represents the quadratic fit {\color{black}$\langle\tau_2\rangle=(-6.45\times10^{-7}\sigma_D^2+2.65\times10^{-4}\sigma_D+0.162)\,\mathrm{s}$, where $\sigma_D$ is expressed in micrometers}, with $R^2=0.62$. }
    \label{fig:times-vs-width}
\end{figure*}

Exponential decay toward a finite late-time infiltration rate has been widely used to describe infiltration dynamics in soil hydrology. In particular, the empirical Horton model, reviewed by Assouline~\cite{https://doi.org/10.1002/wrcr.20155}, describes the decrease in infiltration rate from an initial value toward a steady final rate using a single exponential function. Studies of gravity-driven infiltration in heterogeneous soils have also highlighted how variations in porosity and hydraulic conductivity with depth affect infiltration dynamics and can lead to a progressive reduction in the infiltration rate~\cite{https://doi.org/10.1029/2022WR032963}. Building on these descriptions, we investigate whether the flow-rate transients observed in our pore-scale simulations can be characterized by two distinct relaxation times, rather than a single one, and how these times depend on grain-size statistics and surface tension.

Figure~\ref{fig:fit-comparison} compares single- and bi-exponential fits to the same flow-rate record and over the same fitting interval, for one realization at $\langle D\rangle={\color{black}555.3\,\mu\mathrm{m}}$. In both surface-tension conditions, the bi-exponential curve follows the measured transient more closely, including its rapid early variation and its more gradual late-time approach. The improvement is quantified by an increase in $R^2$ from 0.9158 to 0.9968 with surface tension and from 0.9751 to 0.9987 without it. Thus, the need for two characteristic times is not limited to the capillary case. Since the figure shows one realization, however, it illustrates the quality of the fits and does not by itself quantify their variability across packings.

\begin{figure}[t]
    \centering
    \includegraphics[width=\linewidth]{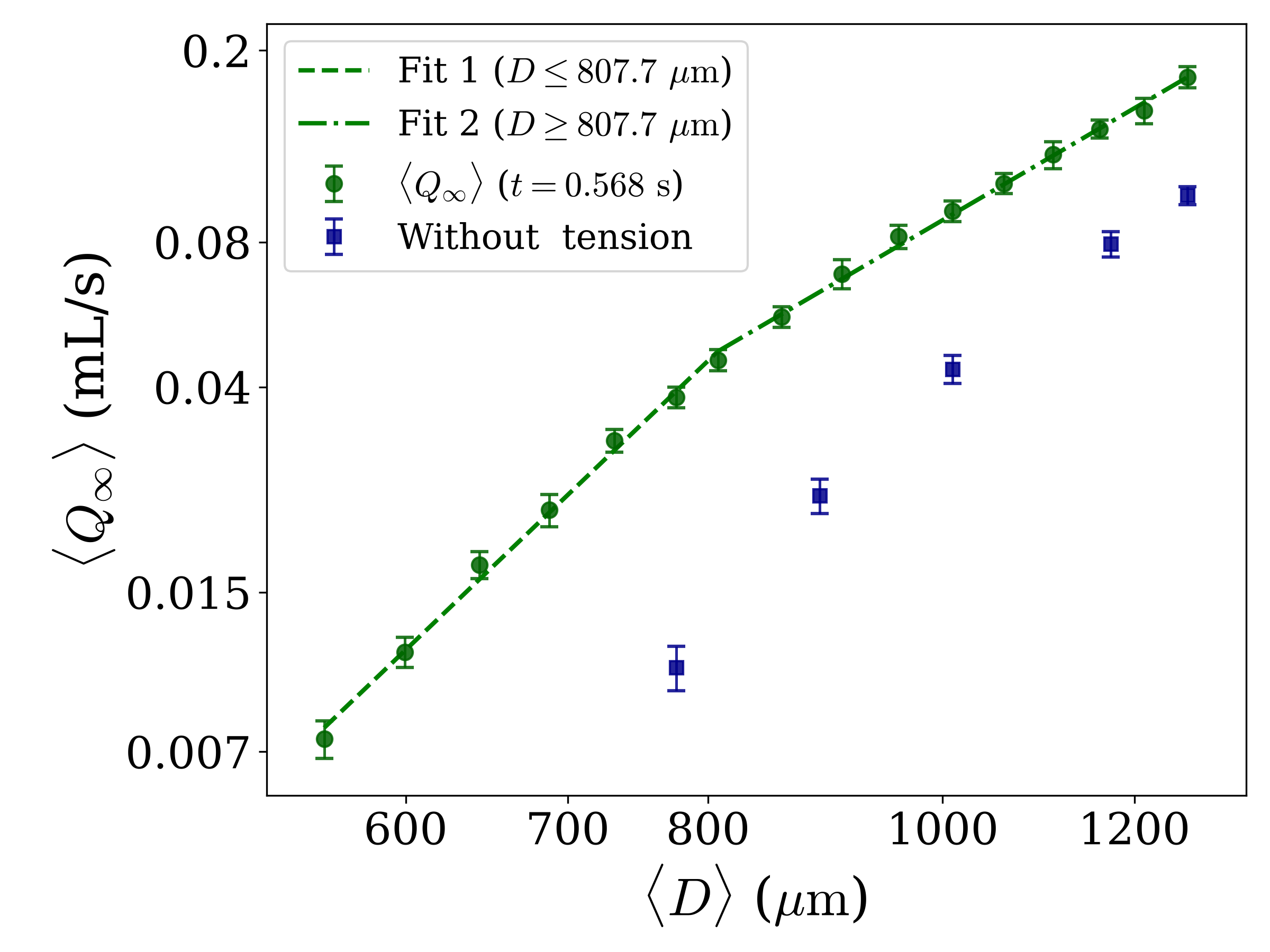}\hspace{0.02\linewidth}
    \caption{\justifying Mean asymptotic volumetric flow rate $\langle Q_\infty\rangle$, estimated from the simulated flow rate at {\color{black}$t=0.568\,\mathrm{s}$}, as a function of the mean grain diameter $\langle D\rangle$. Green circles and blue squares denote simulations with and without surface tension, respectively. Logarithmic axes were used. With surface tension, the dashed and dash-dotted curves represent power-law fits, $\langle Q_\infty\rangle\propto\langle D\rangle^{\alpha_Q}$, for {\color{black}$\langle D\rangle\leq807.7\,\mu\mathrm{m}$ and $\langle D\rangle\geq807.7\,\mu\mathrm{m}$}, respectively. The corresponding exponents are $\alpha_{Q1}=4.81\pm0.15$ ($R^2=0.995$) and $\alpha_{Q2}=2.94\pm0.06$ ($R^2=0.996$). No comparable crossover is apparent without surface tension. }
    \label{fig:flow-vs-diameter}
\end{figure}

The distinct time scales become clearer in Fig.~\ref{fig:times-vs-diameter}, where averages over realizations are plotted against $\langle D\rangle$ at fixed relative polydispersity. With surface tension, the shorter time follows a decreasing power law, $\langle\tau_1\rangle\propto\langle D\rangle^{-0.62\pm0.05}$ ($R^2=0.93$); without surface tension, it is approximately independent of grain diameter over the studied range. By contrast, the longer time increases in both cases: the fitted exponents are $0.64\pm0.04$ with surface tension and $1.1\pm0.1$ without it, with $R^2=0.95$ for both fits. The opposing trends of $\tau_1$ and $\tau_2$ in the capillary case show that the two fitted times should not be treated as interchangeable measures of a single overall response time. The steeper $\tau_2$ dependence without surface tension also indicates a stronger sensitivity of the slow relaxation to grain scale in that series. These fits establish empirical trends over the simulated range; by themselves, they do not uniquely identify the physical mechanism associated with either time.

\begin{figure}[tb]
\centering
    \includegraphics[width=\columnwidth]{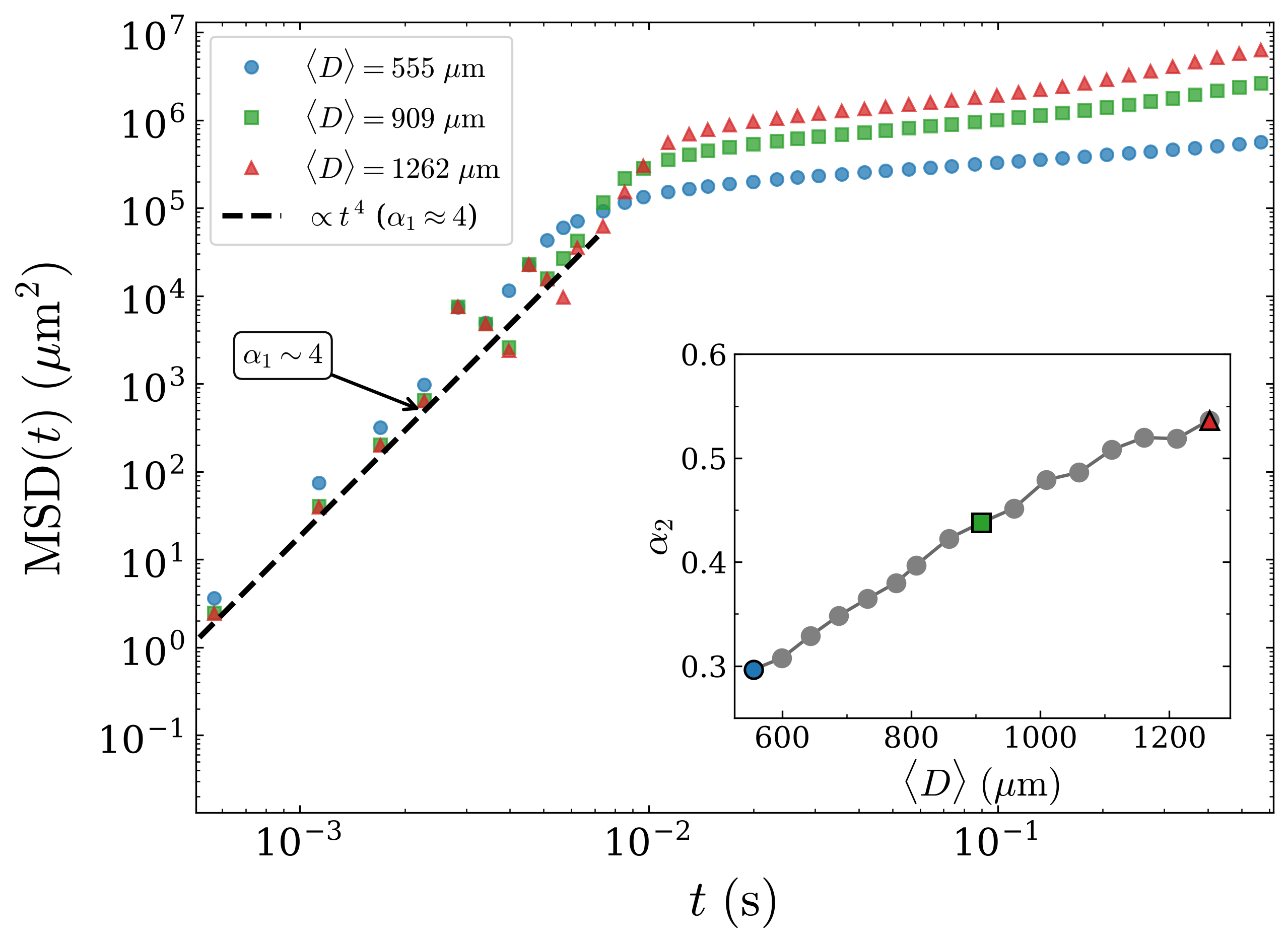}
    \caption{\justifying Time evolution of the mean-squared displacement $\mathrm{MSD}(t)$ for grain packings with relative polydispersity fixed at $\sigma_D/\langle D\rangle=0.5$, shown on logarithmic axes. Blue circles, green squares, and red triangles correspond to mean grain diameters of approximately {\color{black}$555\,\mu\mathrm{m}$, $909\,\mu\mathrm{m}$, and $1262\,\mu\mathrm{m}$}, respectively. The dashed black line is a guide to the early-time scaling $\mathrm{MSD}(t)\propto t^{\alpha_1}$ with $\alpha_1\simeq4$. At later times, the growth becomes sublinear. The inset shows the later-time exponent $\alpha_2$, defined by $\mathrm{MSD}(t)\propto t^{\alpha_2}$, as a function of $\langle D\rangle$. This exponent increases from approximately $0.30$ to $0.54$ over the range studied; the colored markers identify the three cases shown in the main panel.}
    \label{fig:msd}
\end{figure}

{\color{black}Since the liquid is driven only by gravity at $\mathrm{Re}\sim10^{-2}$, these times can be compared with the viscous relaxation time of a tube of diameter $\langle D\rangle$, $\tau_\nu\simeq0.0432\langle D\rangle^2/\nu$~\cite{Batchelor1967}, which ranges from $0.71$ to $3.7\,\mathrm{ms}$, well below $\langle\tau_1\rangle$ and $\langle\tau_2\rangle$. In contrast, $\langle\tau_1\rangle\approx0.008$--$0.017\,\mathrm{s}$ is comparable to the duration of the initial accelerated stage of the interface (Fig.~\ref{fig:msd}), whereas $\langle\tau_2\rangle$ describes the approach of $Q(t)$ to $\langle Q_\infty\rangle$ as the liquid invades the pore network.}

\subsection{{\color{black}Effect of the distribution width}}

Figure~\ref{fig:times-vs-width} isolates the effect of distribution width by fixing the mean diameter at {\color{black}$807.7\,\mu\mathrm{m}$} and including surface tension. The shorter time{\color{black}, $\tau_1$,} changes only weakly as $\sigma_D$ increases, whereas the longer time{\color{black}, $\tau_2$,} first rises and then falls, producing a broad intermediate-width maximum in the data. The quadratic fit places its maximum near {\color{black}$\sigma_D\simeq205\,\mu\mathrm{m}$}, but its moderate coefficient of determination ($R^2=0.62$) means that this value should be regarded as a feature of the fitted curve, not a sharply determined optimum. {\color{black}Therefore, the fast scale $\tau_1$ depends on the characteristic grain size $\langle D\rangle$ but not on the width of the distribution, whereas $\tau_2$ is sensitive to both.} {\color{black}A possible interpretation is that the nearly crystalline monodisperse packing [Fig.~\ref{figSTDFIXED}(a)] offers a similar resistance in all pores, intermediate values of $\sigma_D$ create preferential paths by introducing defects in this nearly crystalline arrangement, and broad distributions fill these paths with small grains, which makes the resistance more uniform again.}

\subsection{{\color{black}Late-time flow rate}}

The late-time flow rates in Fig.~\ref{fig:flow-vs-diameter} provide a complementary measure of throughput. With surface tension, $\langle Q_\infty\rangle$ increases with $\langle D\rangle$, but the power-law fit changes near {\color{black}$807.7\,\mu\mathrm{m}$}: the exponent decreases from $4.8\pm0.2$ below this diameter to $2.94\pm0.06$ above it, with $R^2=0.995$ and $0.996$, respectively. The strong increase at smaller sizes is consistent with a pronounced sensitivity to pore constrictions in this range, while the weaker increase at larger sizes signals a change in the size dependence; the data do not establish a unique cause for the crossover. No analogous crossover is apparent in the series without surface tension. {\color{black}At $555.3\,\mu\mathrm{m}$, its mean flow rate is slightly negative, $(-0.0035\pm0.0003)\,\mathrm{mL\,s^{-1}}$, which is close to zero within the accuracy of the method for the smallest grains. This series is shown only to illustrate that the crossover is absent when $\gamma=0$.}

{\color{black}For $\gamma=0$, gravity alone drives the flow, and Darcy's law with a unit hydraulic gradient gives $\langle Q_\infty\rangle=Akg/\nu$~\cite{Bear1972DynamicsPorousMedia}, where $A$ is the cross-sectional area of the domain. With the Kozeny--Carman permeability, $k=\langle D\rangle^2\phi^3/[180(1-\phi)^2]$~\cite{Carman1997CERD}, and $\phi\approx0.22$--$0.31$ from Fig.~\ref{fig:local-porosity}, this estimate gives $\langle Q_\infty\rangle\approx0.004$--$0.076\,\mathrm{mL\,s^{-1}}$ for $555.3\leq\langle D\rangle\leq1262\,\mu\mathrm{m}$, of the same order as the simulated values; the increase of $\phi$ with $\langle D\rangle$ also makes the dependence steeper than $\langle D\rangle^2$. With surface tension, capillarity competes with gravity on the grain scale, as measured by the Bond number, $\mathrm{Bo}=\rho g\langle D\rangle^2/\gamma$~\cite{Meheust2002}. It increases from $0.39$ to $2.0$ and reaches unity near $0.89\,\mathrm{mm}$, close to the crossover at $807.7\,\mu\mathrm{m}$. Note that $\mathrm{Bo}$ does not depend on $\Delta x$ and $\Delta t$.}

\subsection{{\color{black}Interface motion}}


In Fig.~\ref{fig:msd}, the mean-squared displacement curves show two temporal regimes for the representative grain sizes. At early times, their growth is close to $\mathrm{MSD}(t)\propto t^4${\color{black}, which is consistent with a uniformly accelerated advance of the mean interface height, $\bar h-\bar h_0\propto t^2$}, whereas the later-time growth is sublinear, with fitted exponents between approximately $0.30$ and $0.54$ across the 16 grain-size cases. The inset shows that this later-time exponent increases with $\langle D\rangle$ over the range studied. The change from rapid, strongly superlinear early growth to slower sublinear growth is consistent with an initial rapid interface advance followed by increasingly constrained motion through the pore network. The grain-size dependence of the late-time exponent further indicates that this constrained regime is not the same for all packings. These displacement trends complement the flow-rate fits by describing interface motion rather than the total volumetric throughput. {\color{black}The early regime agrees with free fall, $\bar h-\bar h_0=gt^2/2$, which gives $\mathrm{MSD}(t)\simeq1.2\times10^5\,\mu\mathrm{m}^2$ at $t=0.0084\,\mathrm{s}$. The late-time exponents, $\alpha_2\approx0.30$--$0.54$, are smaller than those expected for an advance at constant Darcy velocity, $\mathrm{MSD}(t)\propto t^2$, or for Lucas--Washburn imbibition, $\mathrm{MSD}(t)\propto t$~\cite{Lucas1918,PhysRev.17.273}, which indicates that the interface moves in a subdiffusive way.}

\section{{\color{black}Conclusions}}\label{sec:4}
The simulations show that transient infiltration through controlled polydisperse grain packings is characterized by two distinct relaxation times. Across the cases examined, a bi-exponential description captures the flow-rate histories better than a single-exponential fit. This result indicates that the approach to late-time flow contains more than one temporal contribution and that the flow history carries information about the pore network beyond its final throughput.

The shorter relaxation time responds most clearly to surface tension. When surface tension is included, this time decreases as the mean grain diameter increases; without surface tension, it is approximately independent of the mean diameter over the range studied. Its dependence on the spread of grain sizes is comparatively weak. {\color{black}Its magnitude is comparable to the duration of the initial gravitational acceleration of the liquid.} Together, these trends make the shorter relaxation time a sensitive descriptor of how capillarity and grain scale shape infiltration.

The longer relaxation time exhibits a different response. It increases with mean grain diameter both with and without surface tension, although the scaling differs between these conditions, and it varies nonmonotonically as the grain-size distribution broadens. {\color{black}Since the flow is driven by gravity at $\mathrm{Re}\sim10^{-2}$, this time is not associated with inertia; it describes the approach of $Q(t)$ to $\langle Q_\infty\rangle$ as the liquid invades the pore network, and its dependence on $\sigma_D$ shows} that the slower part of the relaxation is sensitive to the organization of the pore space. The late-time flow rate also increases with grain size, with a change in scaling across the studied size range when surface tension is present. {\color{black}Without surface tension, $\langle Q_\infty\rangle$ is consistent with gravity-driven Darcy flow, whereas, with surface tension, the change in scaling occurs near $\mathrm{Bo}\approx1$.} Considered together, the transient times and late-time flow provide complementary measures of the hydraulic response of granular packings.

These findings establish flow relaxation as a promising signature for comparing soil-like granular media and motivate its development as a complement to conventional permeability measurements. An important next step is to extend the analysis from the distributions studied here to bimodal and multimodal grain-size distributions constructed from mixtures of two or more Gaussian components. Varying the sizes and relative abundance of the component populations would test how reliably the two-time response distinguishes different granular structures. A further challenge is to represent more realistic soils, which often contain mixtures of sand, silt, and clay, with characteristic particle sizes spanning several orders of magnitude (approximately 50 µm–2 mm for sand, 2–50 µm for silt, and below 2 µm for clay). Resolving such broad and complex distributions may require new modeling strategies beyond the direct pore-scale approach adopted here. Finally, bridging the gap between pore-scale simulations and field-scale applications remains a major challenge. While the present simulations resolve individual grains and pore spaces over millimeter-scale domains, practical applications in agriculture require predictions at much larger scales, potentially extending to meters. Developing suitable upscaling approaches that connect pore-scale dynamics to effective macroscopic descriptions of infiltration will therefore be essential for translating these findings into tools for soil characterization and water-management applications. Further comparisons with experiments on granular samples and natural soils will be needed to assess the practical value of the method.
\vspace{0.5cm}
\begin{acknowledgments}
\justifying
NA and HA acknowledge financial support from the Portuguese Foundation for Science and Technology (FCT) under contracts
No.~\href{https://doi.org/10.54499/UID/00618/2025}{UID/00618/2025},
\href{https://doi.org/10.54499/UID/PRR2/00618/2025}{UID/PRR2/00618/2025},
and
\href{https://doi.org/10.54499/UID/PRR/00618/2025}{UID/PRR/00618/2025}. RC acknowledges financial support from FAPERJ---Funda\c{c}\~ao
Carlos Chagas Filho de Amparo \`a Pesquisa do Estado do Rio de Janeiro (Process No.~SEI-\allowbreak260003/\allowbreak020878/\allowbreak2025) and from CNPq---Conselho Nacional de Desenvolvimento Cient\'ifico e Tecnol\'ogico (Process No.~317149/\allowbreak2025-3). GC acknowledges financial support from CNPq—Conselho Nacional de Desenvolvimento Científico e Tecnológico (Process No. 303981/2025-3). The authors acknowledge the computational resources provided by the Laboratory for Artificial Intelligence Applied to Physics (LAB-IA) at the Brazilian Center for Research in Physics (CBPF), which were used to perform the simulations reported in this work. 
\end{acknowledgments}

\bibliographystyle{apsrev4-2}
\tiny
\bibliography{references}

\begin{thebibliography}{43}%
\makeatletter
\providecommand \@ifxundefined [1]{%
 \@ifx{#1\undefined}
}%
\providecommand \@ifnum [1]{%
 \ifnum #1\expandafter \@firstoftwo
 \else \expandafter \@secondoftwo
 \fi
}%
\providecommand \@ifx [1]{%
 \ifx #1\expandafter \@firstoftwo
 \else \expandafter \@secondoftwo
 \fi
}%
\providecommand \natexlab [1]{#1}%
\providecommand \enquote  [1]{``#1''}%
\providecommand \bibnamefont  [1]{#1}%
\providecommand \bibfnamefont [1]{#1}%
\providecommand \citenamefont [1]{#1}%
\providecommand \href@noop [0]{\@secondoftwo}%
\providecommand \href [0]{\begingroup \@sanitize@url \@href}%
\providecommand \@href[1]{\@@startlink{#1}\@@href}%
\providecommand \@@href[1]{\endgroup#1\@@endlink}%
\providecommand \@sanitize@url [0]{\catcode `\\12\catcode `\$12\catcode `\&12\catcode `\#12\catcode `\^12\catcode `\_12\catcode `\%12\relax}%
\providecommand \@@startlink[1]{}%
\providecommand \@@endlink[0]{}%
\providecommand \url  [0]{\begingroup\@sanitize@url \@url }%
\providecommand \@url [1]{\endgroup\@href {#1}{\urlprefix }}%
\providecommand \urlprefix  [0]{URL }%
\providecommand \Eprint [0]{\href }%
\providecommand \doibase [0]{https://doi.org/}%
\providecommand \selectlanguage [0]{\@gobble}%
\providecommand \bibinfo  [0]{\@secondoftwo}%
\providecommand \bibfield  [0]{\@secondoftwo}%
\providecommand \translation [1]{[#1]}%
\providecommand \BibitemOpen [0]{}%
\providecommand \bibitemStop [0]{}%
\providecommand \bibitemNoStop [0]{.\EOS\space}%
\providecommand \EOS [0]{\spacefactor3000\relax}%
\providecommand \BibitemShut  [1]{\csname bibitem#1\endcsname}%
\let\auto@bib@innerbib\@empty
\bibitem [{\citenamefont {Bear}(1972)}]{Bear1972DynamicsPorousMedia}%
  \BibitemOpen
  \bibfield  {author} {\bibinfo {author} {\bibfnamefont {J.}~\bibnamefont {Bear}},\ }\href@noop {} {\emph {\bibinfo {title} {Dynamics of Fluids in Porous Media}}}\ (\bibinfo  {publisher} {American Elsevier Publishing Company},\ \bibinfo {address} {New York},\ \bibinfo {year} {1972})\BibitemShut {NoStop}%
\bibitem [{\citenamefont {Carman}(1997)}]{Carman1997CERD}%
  \BibitemOpen
  \bibfield  {author} {\bibinfo {author} {\bibfnamefont {P.~C.}\ \bibnamefont {Carman}},\ }\href {https://doi.org/10.1016/S0263-8762(97)80003-2} {\bibfield  {journal} {\bibinfo  {journal} {Chemical Engineering Research and Design}\ }\textbf {\bibinfo {volume} {75}},\ \bibinfo {pages} {S32} (\bibinfo {year} {1997})}\BibitemShut {NoStop}%
\bibitem [{\citenamefont {Mualem}(1976)}]{Mualem1976WRR}%
  \BibitemOpen
  \bibfield  {author} {\bibinfo {author} {\bibfnamefont {Y.}~\bibnamefont {Mualem}},\ }\href {https://doi.org/10.1029/WR012i003p00513} {\bibfield  {journal} {\bibinfo  {journal} {Water Resources Research}\ }\textbf {\bibinfo {volume} {12}},\ \bibinfo {pages} {513} (\bibinfo {year} {1976})}\BibitemShut {NoStop}%
\bibitem [{\citenamefont {van Genuchten}(1980)}]{vanGenuchten1980SSSAJ}%
  \BibitemOpen
  \bibfield  {author} {\bibinfo {author} {\bibfnamefont {M.~T.}\ \bibnamefont {van Genuchten}},\ }\href {https://doi.org/10.2136/sssaj1980.03615995004400050002x} {\bibfield  {journal} {\bibinfo  {journal} {Soil Science Society of America Journal}\ }\textbf {\bibinfo {volume} {44}},\ \bibinfo {pages} {892} (\bibinfo {year} {1980})}\BibitemShut {NoStop}%
\bibitem [{\citenamefont {Cernicchiaro}\ \emph {et~al.}(2019)\citenamefont {Cernicchiaro}, \citenamefont {Barmak},\ and\ \citenamefont {Teixeira}}]{CERNICCHIARO201958}%
  \BibitemOpen
  \bibfield  {author} {\bibinfo {author} {\bibfnamefont {G.}~\bibnamefont {Cernicchiaro}}, \bibinfo {author} {\bibfnamefont {R.}~\bibnamefont {Barmak}},\ and\ \bibinfo {author} {\bibfnamefont {W.}~\bibnamefont {Teixeira}},\ }\href {https://doi.org/https://doi.org/10.1016/j.jhydrol.2019.06.034} {\bibfield  {journal} {\bibinfo  {journal} {Journal of Hydrology}\ }\textbf {\bibinfo {volume} {576}},\ \bibinfo {pages} {58} (\bibinfo {year} {2019})}\BibitemShut {NoStop}%
\bibitem [{\citenamefont {Blunt}\ \emph {et~al.}(2013)\citenamefont {Blunt}, \citenamefont {Bijeljic}, \citenamefont {Dong}, \citenamefont {Gharbi}, \citenamefont {Iglauer}, \citenamefont {Mostaghimi}, \citenamefont {Paluszny},\ and\ \citenamefont {Pentland}}]{Blunt2013PoreScaleImaging}%
  \BibitemOpen
  \bibfield  {author} {\bibinfo {author} {\bibfnamefont {M.~J.}\ \bibnamefont {Blunt}}, \bibinfo {author} {\bibfnamefont {B.}~\bibnamefont {Bijeljic}}, \bibinfo {author} {\bibfnamefont {H.}~\bibnamefont {Dong}}, \bibinfo {author} {\bibfnamefont {O.}~\bibnamefont {Gharbi}}, \bibinfo {author} {\bibfnamefont {S.}~\bibnamefont {Iglauer}}, \bibinfo {author} {\bibfnamefont {P.}~\bibnamefont {Mostaghimi}}, \bibinfo {author} {\bibfnamefont {A.}~\bibnamefont {Paluszny}},\ and\ \bibinfo {author} {\bibfnamefont {C.}~\bibnamefont {Pentland}},\ }\href {https://doi.org/10.1016/j.advwatres.2012.03.003} {\bibfield  {journal} {\bibinfo  {journal} {Advances in Water Resources}\ }\textbf {\bibinfo {volume} {51}},\ \bibinfo {pages} {197} (\bibinfo {year} {2013})}\BibitemShut {NoStop}%
\bibitem [{\citenamefont {Pan}\ \emph {et~al.}(2004)\citenamefont {Pan}, \citenamefont {Hilpert},\ and\ \citenamefont {Miller}}]{Pan2004TwoPhaseLBM}%
  \BibitemOpen
  \bibfield  {author} {\bibinfo {author} {\bibfnamefont {C.}~\bibnamefont {Pan}}, \bibinfo {author} {\bibfnamefont {M.}~\bibnamefont {Hilpert}},\ and\ \bibinfo {author} {\bibfnamefont {C.~T.}\ \bibnamefont {Miller}},\ }\href {https://doi.org/10.1029/2003WR002120} {\bibfield  {journal} {\bibinfo  {journal} {Water Resources Research}\ }\textbf {\bibinfo {volume} {40}},\ \bibinfo {pages} {W01501} (\bibinfo {year} {2004})}\BibitemShut {NoStop}%
\bibitem [{\citenamefont {{van der Hoef}}\ \emph {et~al.}(2005)\citenamefont {{van der Hoef}}, \citenamefont {Beetstra},\ and\ \citenamefont {Kuipers}}]{vanDerHoef2005JFM}%
  \BibitemOpen
  \bibfield  {author} {\bibinfo {author} {\bibfnamefont {M.~A.}\ \bibnamefont {{van der Hoef}}}, \bibinfo {author} {\bibfnamefont {R.}~\bibnamefont {Beetstra}},\ and\ \bibinfo {author} {\bibfnamefont {J.~A.~M.}\ \bibnamefont {Kuipers}},\ }\href {https://doi.org/10.1017/S0022112004003295} {\bibfield  {journal} {\bibinfo  {journal} {Journal of Fluid Mechanics}\ }\textbf {\bibinfo {volume} {528}},\ \bibinfo {pages} {233} (\bibinfo {year} {2005})}\BibitemShut {NoStop}%
\bibitem [{\citenamefont {Bakhshian}\ \emph {et~al.}(2020)\citenamefont {Bakhshian}, \citenamefont {Murakami}, \citenamefont {Hosseini},\ and\ \citenamefont {Kang}}]{Bakhshian2020ImbibitionScaling}%
  \BibitemOpen
  \bibfield  {author} {\bibinfo {author} {\bibfnamefont {S.}~\bibnamefont {Bakhshian}}, \bibinfo {author} {\bibfnamefont {M.}~\bibnamefont {Murakami}}, \bibinfo {author} {\bibfnamefont {S.~A.}\ \bibnamefont {Hosseini}},\ and\ \bibinfo {author} {\bibfnamefont {Q.}~\bibnamefont {Kang}},\ }\href {https://doi.org/10.1029/2020GL087914} {\bibfield  {journal} {\bibinfo  {journal} {Geophysical Research Letters}\ }\textbf {\bibinfo {volume} {47}},\ \bibinfo {pages} {e2020GL087914} (\bibinfo {year} {2020})}\BibitemShut {NoStop}%
\bibitem [{\citenamefont {Matias}\ \emph {et~al.}(2026)\citenamefont {Matias}, \citenamefont {Coelho}, \citenamefont {Carmona}, \citenamefont {Jr.},\ and\ \citenamefont {Araújo}}]{matias2026porositymaterialdisorderdrive}%
  \BibitemOpen
  \bibfield  {author} {\bibinfo {author} {\bibfnamefont {A.~F.~V.}\ \bibnamefont {Matias}}, \bibinfo {author} {\bibfnamefont {R.~C.~V.}\ \bibnamefont {Coelho}}, \bibinfo {author} {\bibfnamefont {H.~A.}\ \bibnamefont {Carmona}}, \bibinfo {author} {\bibfnamefont {J.~S.~A.}\ \bibnamefont {Jr.}},\ and\ \bibinfo {author} {\bibfnamefont {N.~A.~M.}\ \bibnamefont {Araújo}},\ }\href {https://arxiv.org/abs/2604.08025} {\bibinfo {title} {Porosity and material disorder drive distinct channelization transition}} (\bibinfo {year} {2026}),\ \Eprint {https://arxiv.org/abs/2604.08025} {arXiv:2604.08025 [physics.flu-dyn]} \BibitemShut {NoStop}%
\bibitem [{\citenamefont {Liu}\ \emph {et~al.}(2022)\citenamefont {Liu}, \citenamefont {Chen}, \citenamefont {Sun}, \citenamefont {Lei}, \citenamefont {Zeng},\ and\ \citenamefont {Cai}}]{Liu2022GrainPackingImbibition}%
  \BibitemOpen
  \bibfield  {author} {\bibinfo {author} {\bibfnamefont {Y.}~\bibnamefont {Liu}}, \bibinfo {author} {\bibfnamefont {M.}~\bibnamefont {Chen}}, \bibinfo {author} {\bibfnamefont {S.}~\bibnamefont {Sun}}, \bibinfo {author} {\bibfnamefont {Z.}~\bibnamefont {Lei}}, \bibinfo {author} {\bibfnamefont {J.}~\bibnamefont {Zeng}},\ and\ \bibinfo {author} {\bibfnamefont {J.}~\bibnamefont {Cai}},\ }\href {https://doi.org/10.1016/j.jhydrol.2022.127484} {\bibfield  {journal} {\bibinfo  {journal} {Journal of Hydrology}\ }\textbf {\bibinfo {volume} {607}},\ \bibinfo {pages} {127484} (\bibinfo {year} {2022})}\BibitemShut {NoStop}%
\bibitem [{\citenamefont {Washburn}(1921)}]{PhysRev.17.273}%
  \BibitemOpen
  \bibfield  {author} {\bibinfo {author} {\bibfnamefont {E.~W.}\ \bibnamefont {Washburn}},\ }\href {https://doi.org/10.1103/PhysRev.17.273} {\bibfield  {journal} {\bibinfo  {journal} {Phys. Rev.}\ }\textbf {\bibinfo {volume} {17}},\ \bibinfo {pages} {273} (\bibinfo {year} {1921})}\BibitemShut {NoStop}%
\bibitem [{\citenamefont {Sedahmed}\ and\ \citenamefont {Coelho}(2024)}]{10.1063/5.0228835}%
  \BibitemOpen
  \bibfield  {author} {\bibinfo {author} {\bibfnamefont {M.}~\bibnamefont {Sedahmed}}\ and\ \bibinfo {author} {\bibfnamefont {R.~C.~V.}\ \bibnamefont {Coelho}},\ }\href {https://doi.org/10.1063/5.0228835} {\bibfield  {journal} {\bibinfo  {journal} {Physics of Fluids}\ }\textbf {\bibinfo {volume} {36}},\ \bibinfo {pages} {092117} (\bibinfo {year} {2024})}\BibitemShut {NoStop}%
\bibitem [{\citenamefont {Lenormand}\ \emph {et~al.}(1988)\citenamefont {Lenormand}, \citenamefont {Touboul},\ and\ \citenamefont {Zarcone}}]{Lenormand1988JFM}%
  \BibitemOpen
  \bibfield  {author} {\bibinfo {author} {\bibfnamefont {R.}~\bibnamefont {Lenormand}}, \bibinfo {author} {\bibfnamefont {E.}~\bibnamefont {Touboul}},\ and\ \bibinfo {author} {\bibfnamefont {C.}~\bibnamefont {Zarcone}},\ }\href {https://doi.org/10.1017/S0022112088000953} {\bibfield  {journal} {\bibinfo  {journal} {Journal of Fluid Mechanics}\ }\textbf {\bibinfo {volume} {189}},\ \bibinfo {pages} {165} (\bibinfo {year} {1988})}\BibitemShut {NoStop}%
\bibitem [{\citenamefont {Holtzman}\ and\ \citenamefont {Segre}(2015)}]{HoltzmanSegre2015PRL}%
  \BibitemOpen
  \bibfield  {author} {\bibinfo {author} {\bibfnamefont {R.}~\bibnamefont {Holtzman}}\ and\ \bibinfo {author} {\bibfnamefont {E.}~\bibnamefont {Segre}},\ }\href {https://doi.org/10.1103/PhysRevLett.115.164501} {\bibfield  {journal} {\bibinfo  {journal} {Physical Review Letters}\ }\textbf {\bibinfo {volume} {115}},\ \bibinfo {pages} {164501} (\bibinfo {year} {2015})}\BibitemShut {NoStop}%
\bibitem [{\citenamefont {Almeida}\ \emph {et~al.}(2026)\citenamefont {Almeida}, \citenamefont {Matias}, \citenamefont {Coelho},\ and\ \citenamefont {Araujo}}]{almeida2026imbibitiondynamicsdissolutiondrivenfluid}%
  \BibitemOpen
  \bibfield  {author} {\bibinfo {author} {\bibfnamefont {H.~W.}\ \bibnamefont {Almeida}}, \bibinfo {author} {\bibfnamefont {A.~F.~V.}\ \bibnamefont {Matias}}, \bibinfo {author} {\bibfnamefont {R.~C.~V.}\ \bibnamefont {Coelho}},\ and\ \bibinfo {author} {\bibfnamefont {N.~A.~M.}\ \bibnamefont {Araujo}},\ }\href {https://arxiv.org/abs/2610.13169} {\bibinfo {title} {Imbibition dynamics under dissolution-driven fluid thickening}} (\bibinfo {year} {2026}),\ \Eprint {https://arxiv.org/abs/2610.13169} {arXiv:2610.13169 [cond-mat.soft]} \BibitemShut {NoStop}%
\bibitem [{\citenamefont {Cheng}\ \emph {et~al.}(2023)\citenamefont {Cheng}, \citenamefont {Gao}, \citenamefont {Tong}, \citenamefont {Zhang},\ and\ \citenamefont {Ning}}]{Cheng2023InertialForcedImbibition}%
  \BibitemOpen
  \bibfield  {author} {\bibinfo {author} {\bibfnamefont {Z.}~\bibnamefont {Cheng}}, \bibinfo {author} {\bibfnamefont {H.}~\bibnamefont {Gao}}, \bibinfo {author} {\bibfnamefont {S.}~\bibnamefont {Tong}}, \bibinfo {author} {\bibfnamefont {W.}~\bibnamefont {Zhang}},\ and\ \bibinfo {author} {\bibfnamefont {Z.}~\bibnamefont {Ning}},\ }\href {https://doi.org/10.1016/j.ces.2023.118921} {\bibfield  {journal} {\bibinfo  {journal} {Chemical Engineering Science}\ }\textbf {\bibinfo {volume} {278}},\ \bibinfo {pages} {118921} (\bibinfo {year} {2023})}\BibitemShut {NoStop}%
\bibitem [{\citenamefont {Chen}\ and\ \citenamefont {Doolen}(1998)}]{ChenDoolen1998ARFM}%
  \BibitemOpen
  \bibfield  {author} {\bibinfo {author} {\bibfnamefont {S.}~\bibnamefont {Chen}}\ and\ \bibinfo {author} {\bibfnamefont {G.~D.}\ \bibnamefont {Doolen}},\ }\href {https://doi.org/10.1146/annurev.fluid.30.1.329} {\bibfield  {journal} {\bibinfo  {journal} {Annual Review of Fluid Mechanics}\ }\textbf {\bibinfo {volume} {30}},\ \bibinfo {pages} {329} (\bibinfo {year} {1998})}\BibitemShut {NoStop}%
\bibitem [{\citenamefont {Aidun}\ and\ \citenamefont {Clausen}(2010)}]{AidunClausen2010ARFM}%
  \BibitemOpen
  \bibfield  {author} {\bibinfo {author} {\bibfnamefont {C.~K.}\ \bibnamefont {Aidun}}\ and\ \bibinfo {author} {\bibfnamefont {J.~R.}\ \bibnamefont {Clausen}},\ }\href {https://doi.org/10.1146/annurev-fluid-121108-145519} {\bibfield  {journal} {\bibinfo  {journal} {Annual Review of Fluid Mechanics}\ }\textbf {\bibinfo {volume} {42}},\ \bibinfo {pages} {439} (\bibinfo {year} {2010})}\BibitemShut {NoStop}%
\bibitem [{\citenamefont {Kr\"{u}ger}\ \emph {et~al.}(2017)\citenamefont {Kr\"{u}ger}, \citenamefont {Kusumaatmaja}, \citenamefont {Kuzmin}, \citenamefont {Shardt}, \citenamefont {Silva},\ and\ \citenamefont {Viggen}}]{Krger2017}%
  \BibitemOpen
  \bibfield  {author} {\bibinfo {author} {\bibfnamefont {T.}~\bibnamefont {Kr\"{u}ger}}, \bibinfo {author} {\bibfnamefont {H.}~\bibnamefont {Kusumaatmaja}}, \bibinfo {author} {\bibfnamefont {A.}~\bibnamefont {Kuzmin}}, \bibinfo {author} {\bibfnamefont {O.}~\bibnamefont {Shardt}}, \bibinfo {author} {\bibfnamefont {G.}~\bibnamefont {Silva}},\ and\ \bibinfo {author} {\bibfnamefont {E.~M.}\ \bibnamefont {Viggen}},\ }\href {https://doi.org/10.1007/978-3-319-44649-3} {\emph {\bibinfo {title} {The Lattice Boltzmann Method: Principles and Practice}}}\ (\bibinfo  {publisher} {Springer International Publishing},\ \bibinfo {year} {2017})\BibitemShut {NoStop}%
\bibitem [{\citenamefont {Guo}\ and\ \citenamefont {Shu}(2013)}]{GuoShu2013LBMEngineering}%
  \BibitemOpen
  \bibfield  {author} {\bibinfo {author} {\bibfnamefont {Z.}~\bibnamefont {Guo}}\ and\ \bibinfo {author} {\bibfnamefont {C.}~\bibnamefont {Shu}},\ }\href@noop {} {\emph {\bibinfo {title} {Lattice Boltzmann Method and Its Applications in Engineering}}}\ (\bibinfo  {publisher} {World Scientific},\ \bibinfo {year} {2013})\BibitemShut {NoStop}%
\bibitem [{\citenamefont {Succi}(2018)}]{10.1093/oso/9780199592357.001.0001}%
  \BibitemOpen
  \bibfield  {author} {\bibinfo {author} {\bibfnamefont {S.}~\bibnamefont {Succi}},\ }\href {https://doi.org/10.1093/oso/9780199592357.001.0001} {\emph {\bibinfo {title} {The Lattice Boltzmann Equation: For Complex States of Flowing Matter}}}\ (\bibinfo  {publisher} {Oxford University Press},\ \bibinfo {year} {2018})\BibitemShut {NoStop}%
\bibitem [{\citenamefont {Ladd}(1994{\natexlab{a}})}]{Ladd1994JFM1}%
  \BibitemOpen
  \bibfield  {author} {\bibinfo {author} {\bibfnamefont {A.~J.~C.}\ \bibnamefont {Ladd}},\ }\href {https://doi.org/10.1017/S0022112094001771} {\bibfield  {journal} {\bibinfo  {journal} {Journal of Fluid Mechanics}\ }\textbf {\bibinfo {volume} {271}},\ \bibinfo {pages} {285} (\bibinfo {year} {1994}{\natexlab{a}})}\BibitemShut {NoStop}%
\bibitem [{\citenamefont {Ladd}(1994{\natexlab{b}})}]{Ladd1994JFM2}%
  \BibitemOpen
  \bibfield  {author} {\bibinfo {author} {\bibfnamefont {A.~J.~C.}\ \bibnamefont {Ladd}},\ }\href {https://doi.org/10.1017/S0022112094001783} {\bibfield  {journal} {\bibinfo  {journal} {Journal of Fluid Mechanics}\ }\textbf {\bibinfo {volume} {271}},\ \bibinfo {pages} {311} (\bibinfo {year} {1994}{\natexlab{b}})}\BibitemShut {NoStop}%
\bibitem [{\citenamefont {Shan}\ and\ \citenamefont {Chen}(1993)}]{ShanChen1993PRE}%
  \BibitemOpen
  \bibfield  {author} {\bibinfo {author} {\bibfnamefont {X.}~\bibnamefont {Shan}}\ and\ \bibinfo {author} {\bibfnamefont {H.}~\bibnamefont {Chen}},\ }\href {https://doi.org/10.1103/PhysRevE.47.1815} {\bibfield  {journal} {\bibinfo  {journal} {Physical Review E}\ }\textbf {\bibinfo {volume} {47}},\ \bibinfo {pages} {1815} (\bibinfo {year} {1993})}\BibitemShut {NoStop}%
\bibitem [{\citenamefont {Shan}\ and\ \citenamefont {Chen}(1994)}]{ShanChen1994PRE}%
  \BibitemOpen
  \bibfield  {author} {\bibinfo {author} {\bibfnamefont {X.}~\bibnamefont {Shan}}\ and\ \bibinfo {author} {\bibfnamefont {H.}~\bibnamefont {Chen}},\ }\href {https://doi.org/10.1103/PhysRevE.49.2941} {\bibfield  {journal} {\bibinfo  {journal} {Physical Review E}\ }\textbf {\bibinfo {volume} {49}},\ \bibinfo {pages} {2941} (\bibinfo {year} {1994})}\BibitemShut {NoStop}%
\bibitem [{\citenamefont {Swift}\ \emph {et~al.}(1995)\citenamefont {Swift}, \citenamefont {Osborn},\ and\ \citenamefont {Yeomans}}]{Swift1995PRL}%
  \BibitemOpen
  \bibfield  {author} {\bibinfo {author} {\bibfnamefont {M.~R.}\ \bibnamefont {Swift}}, \bibinfo {author} {\bibfnamefont {W.~R.}\ \bibnamefont {Osborn}},\ and\ \bibinfo {author} {\bibfnamefont {J.~M.}\ \bibnamefont {Yeomans}},\ }\href {https://doi.org/10.1103/PhysRevLett.75.830} {\bibfield  {journal} {\bibinfo  {journal} {Physical Review Letters}\ }\textbf {\bibinfo {volume} {75}},\ \bibinfo {pages} {830} (\bibinfo {year} {1995})}\BibitemShut {NoStop}%
\bibitem [{\citenamefont {Martys}\ and\ \citenamefont {Chen}(1996)}]{MartysChen1996PRE}%
  \BibitemOpen
  \bibfield  {author} {\bibinfo {author} {\bibfnamefont {N.~S.}\ \bibnamefont {Martys}}\ and\ \bibinfo {author} {\bibfnamefont {H.}~\bibnamefont {Chen}},\ }\href {https://doi.org/10.1103/PhysRevE.53.743} {\bibfield  {journal} {\bibinfo  {journal} {Physical Review E}\ }\textbf {\bibinfo {volume} {53}},\ \bibinfo {pages} {743} (\bibinfo {year} {1996})}\BibitemShut {NoStop}%
\bibitem [{\citenamefont {Körner}\ \emph {et~al.}(2005)\citenamefont {Körner}, \citenamefont {Thies}, \citenamefont {Hofmann}, \citenamefont {Thürey},\ and\ \citenamefont {Rüde}}]{Korner2005}%
  \BibitemOpen
  \bibfield  {author} {\bibinfo {author} {\bibfnamefont {C.}~\bibnamefont {Körner}}, \bibinfo {author} {\bibfnamefont {M.}~\bibnamefont {Thies}}, \bibinfo {author} {\bibfnamefont {T.}~\bibnamefont {Hofmann}}, \bibinfo {author} {\bibfnamefont {N.}~\bibnamefont {Thürey}},\ and\ \bibinfo {author} {\bibfnamefont {U.}~\bibnamefont {Rüde}},\ }\href {https://doi.org/10.1007/s10955-005-8879-8} {\bibfield  {journal} {\bibinfo  {journal} {Journal of Statistical Physics}\ }\textbf {\bibinfo {volume} {121}},\ \bibinfo {pages} {179} (\bibinfo {year} {2005})}\BibitemShut {NoStop}%
\bibitem [{\citenamefont {Thorimbert}\ \emph {et~al.}(2021)\citenamefont {Thorimbert}, \citenamefont {Chopard},\ and\ \citenamefont {Lätt}}]{THORIMBERT2021101338}%
  \BibitemOpen
  \bibfield  {author} {\bibinfo {author} {\bibfnamefont {Y.}~\bibnamefont {Thorimbert}}, \bibinfo {author} {\bibfnamefont {B.}~\bibnamefont {Chopard}},\ and\ \bibinfo {author} {\bibfnamefont {J.}~\bibnamefont {Lätt}},\ }\href {https://doi.org/https://doi.org/10.1016/j.mex.2021.101338} {\bibfield  {journal} {\bibinfo  {journal} {MethodsX}\ }\textbf {\bibinfo {volume} {8}},\ \bibinfo {pages} {101338} (\bibinfo {year} {2021})}\BibitemShut {NoStop}%
\bibitem [{\citenamefont {Bogner}\ \emph {et~al.}(2016)\citenamefont {Bogner}, \citenamefont {R\"ude},\ and\ \citenamefont {Harting}}]{PhysRevE.93.043302}%
  \BibitemOpen
  \bibfield  {author} {\bibinfo {author} {\bibfnamefont {S.}~\bibnamefont {Bogner}}, \bibinfo {author} {\bibfnamefont {U.}~\bibnamefont {R\"ude}},\ and\ \bibinfo {author} {\bibfnamefont {J.}~\bibnamefont {Harting}},\ }\href {https://doi.org/10.1103/PhysRevE.93.043302} {\bibfield  {journal} {\bibinfo  {journal} {Phys. Rev. E}\ }\textbf {\bibinfo {volume} {93}},\ \bibinfo {pages} {043302} (\bibinfo {year} {2016})}\BibitemShut {NoStop}%
\bibitem [{\citenamefont {Liu}\ \emph {et~al.}(2021)\citenamefont {Liu}, \citenamefont {Sun}, \citenamefont {Wu}, \citenamefont {Wei},\ and\ \citenamefont {Hou}}]{Liu2021SpontaneousImbibitionLBM}%
  \BibitemOpen
  \bibfield  {author} {\bibinfo {author} {\bibfnamefont {H.}~\bibnamefont {Liu}}, \bibinfo {author} {\bibfnamefont {S.}~\bibnamefont {Sun}}, \bibinfo {author} {\bibfnamefont {R.}~\bibnamefont {Wu}}, \bibinfo {author} {\bibfnamefont {B.}~\bibnamefont {Wei}},\ and\ \bibinfo {author} {\bibfnamefont {J.}~\bibnamefont {Hou}},\ }\href {https://doi.org/10.1029/2020WR029219} {\bibfield  {journal} {\bibinfo  {journal} {Water Resources Research}\ }\textbf {\bibinfo {volume} {57}},\ \bibinfo {pages} {e2020WR029219} (\bibinfo {year} {2021})}\BibitemShut {NoStop}%
\bibitem [{\citenamefont {Ramstad}\ \emph {et~al.}(2010)\citenamefont {Ramstad}, \citenamefont {{\O}ren},\ and\ \citenamefont {Bakke}}]{Ramstad2010SPEJ}%
  \BibitemOpen
  \bibfield  {author} {\bibinfo {author} {\bibfnamefont {T.}~\bibnamefont {Ramstad}}, \bibinfo {author} {\bibfnamefont {P.-E.}\ \bibnamefont {{\O}ren}},\ and\ \bibinfo {author} {\bibfnamefont {S.}~\bibnamefont {Bakke}},\ }\href {https://doi.org/10.2118/124617-PA} {\bibfield  {journal} {\bibinfo  {journal} {SPE Journal}\ }\textbf {\bibinfo {volume} {15}},\ \bibinfo {pages} {917} (\bibinfo {year} {2010})}\BibitemShut {NoStop}%
\bibitem [{\citenamefont {Sedahmed}\ \emph {et~al.}(2022)\citenamefont {Sedahmed}, \citenamefont {Coelho}, \citenamefont {Araújo}, \citenamefont {Wahba},\ and\ \citenamefont {Warda}}]{10.1063/5.0107361}%
  \BibitemOpen
  \bibfield  {author} {\bibinfo {author} {\bibfnamefont {M.}~\bibnamefont {Sedahmed}}, \bibinfo {author} {\bibfnamefont {R.~C.~V.}\ \bibnamefont {Coelho}}, \bibinfo {author} {\bibfnamefont {N.~A.~M.}\ \bibnamefont {Araújo}}, \bibinfo {author} {\bibfnamefont {E.~M.}\ \bibnamefont {Wahba}},\ and\ \bibinfo {author} {\bibfnamefont {H.~A.}\ \bibnamefont {Warda}},\ }\href {https://doi.org/10.1063/5.0107361} {\bibfield  {journal} {\bibinfo  {journal} {Physics of Fluids}\ }\textbf {\bibinfo {volume} {34}},\ \bibinfo {pages} {103303} (\bibinfo {year} {2022})}\BibitemShut {NoStop}%
\bibitem [{\citenamefont {Schwarzmeier}\ and\ \citenamefont {Rüde}(2022)}]{10.1063/5.0131159}%
  \BibitemOpen
  \bibfield  {author} {\bibinfo {author} {\bibfnamefont {C.}~\bibnamefont {Schwarzmeier}}\ and\ \bibinfo {author} {\bibfnamefont {U.}~\bibnamefont {Rüde}},\ }\href {https://doi.org/10.1063/5.0131159} {\bibfield  {journal} {\bibinfo  {journal} {AIP Advances}\ }\textbf {\bibinfo {volume} {12}},\ \bibinfo {pages} {115324} (\bibinfo {year} {2022})}\BibitemShut {NoStop}%
\bibitem [{\citenamefont {M\'eheust}\ \emph {et~al.}(2002)\citenamefont {M\'eheust}, \citenamefont {L{\o}voll}, \citenamefont {M{\aa}l{\o}y},\ and\ \citenamefont {Schmittbuhl}}]{Meheust2002}%
  \BibitemOpen
  \bibfield  {author} {\bibinfo {author} {\bibfnamefont {Y.}~\bibnamefont {M\'eheust}}, \bibinfo {author} {\bibfnamefont {G.}~\bibnamefont {L{\o}voll}}, \bibinfo {author} {\bibfnamefont {K.~J.}\ \bibnamefont {M{\aa}l{\o}y}},\ and\ \bibinfo {author} {\bibfnamefont {J.}~\bibnamefont {Schmittbuhl}},\ }\href@noop {} {\bibfield  {journal} {\bibinfo  {journal} {Phys. Rev. E}\ }\textbf {\bibinfo {volume} {66}},\ \bibinfo {pages} {051603} (\bibinfo {year} {2002})}\BibitemShut {NoStop}%
\bibitem [{\citenamefont {Bhatnagar}\ \emph {et~al.}(1954)\citenamefont {Bhatnagar}, \citenamefont {Gross},\ and\ \citenamefont {Krook}}]{bgk1954collision}%
  \BibitemOpen
  \bibfield  {author} {\bibinfo {author} {\bibfnamefont {P.~L.}\ \bibnamefont {Bhatnagar}}, \bibinfo {author} {\bibfnamefont {E.~P.}\ \bibnamefont {Gross}},\ and\ \bibinfo {author} {\bibfnamefont {M.}~\bibnamefont {Krook}},\ }\href {https://doi.org/10.1103/PhysRev.94.511} {\bibfield  {journal} {\bibinfo  {journal} {Phys. Rev.}\ }\textbf {\bibinfo {volume} {94}},\ \bibinfo {pages} {511} (\bibinfo {year} {1954})}\BibitemShut {NoStop}%
\bibitem [{\citenamefont {Guo}\ \emph {et~al.}(2002)\citenamefont {Guo}, \citenamefont {Zheng},\ and\ \citenamefont {Shi}}]{Guo2002Forcing}%
  \BibitemOpen
  \bibfield  {author} {\bibinfo {author} {\bibfnamefont {Z.}~\bibnamefont {Guo}}, \bibinfo {author} {\bibfnamefont {C.}~\bibnamefont {Zheng}},\ and\ \bibinfo {author} {\bibfnamefont {B.}~\bibnamefont {Shi}},\ }\href {https://doi.org/10.1103/PhysRevE.65.046308} {\bibfield  {journal} {\bibinfo  {journal} {Phys. Rev. E}\ }\textbf {\bibinfo {volume} {65}},\ \bibinfo {pages} {046308} (\bibinfo {year} {2002})}\BibitemShut {NoStop}%
\bibitem [{\citenamefont {Batchelor}(1967)}]{Batchelor1967}%
  \BibitemOpen
  \bibfield  {author} {\bibinfo {author} {\bibfnamefont {G.~K.}\ \bibnamefont {Batchelor}},\ }\href@noop {} {\emph {\bibinfo {title} {An Introduction to Fluid Dynamics}}}\ (\bibinfo  {publisher} {Cambridge University Press},\ \bibinfo {address} {Cambridge},\ \bibinfo {year} {1967})\BibitemShut {NoStop}%
\bibitem [{\citenamefont {Ramadugu}\ \emph {et~al.}(2013)\citenamefont {Ramadugu}, \citenamefont {Thampi}, \citenamefont {Adhikari}, \citenamefont {Succi},\ and\ \citenamefont {Ansumali}}]{Ramadugu_2013}%
  \BibitemOpen
  \bibfield  {author} {\bibinfo {author} {\bibfnamefont {R.}~\bibnamefont {Ramadugu}}, \bibinfo {author} {\bibfnamefont {S.~P.}\ \bibnamefont {Thampi}}, \bibinfo {author} {\bibfnamefont {R.}~\bibnamefont {Adhikari}}, \bibinfo {author} {\bibfnamefont {S.}~\bibnamefont {Succi}},\ and\ \bibinfo {author} {\bibfnamefont {S.}~\bibnamefont {Ansumali}},\ }\href {https://doi.org/10.1209/0295-5075/101/50006} {\bibfield  {journal} {\bibinfo  {journal} {Europhysics Letters}\ }\textbf {\bibinfo {volume} {101}},\ \bibinfo {pages} {50006} (\bibinfo {year} {2013})}\BibitemShut {NoStop}%
\bibitem [{\citenamefont {Assouline}(2013)}]{https://doi.org/10.1002/wrcr.20155}%
  \BibitemOpen
  \bibfield  {author} {\bibinfo {author} {\bibfnamefont {S.}~\bibnamefont {Assouline}},\ }\href {https://doi.org/https://doi.org/10.1002/wrcr.20155} {\bibfield  {journal} {\bibinfo  {journal} {Water Resources Research}\ }\textbf {\bibinfo {volume} {49}},\ \bibinfo {pages} {1755} (\bibinfo {year} {2013})}\BibitemShut {NoStop}%
\bibitem [{\citenamefont {Shadab}\ and\ \citenamefont {Hesse}()}]{https://doi.org/10.1029/2022WR032963}%
  \BibitemOpen
  \bibfield  {author} {\bibinfo {author} {\bibfnamefont {M.~A.}\ \bibnamefont {Shadab}}\ and\ \bibinfo {author} {\bibfnamefont {M.~A.}\ \bibnamefont {Hesse}},\ }\href {https://doi.org/https://doi.org/10.1029/2022WR032963} {\bibfield  {journal} {\bibinfo  {journal} {Water Resources Research}\ }\textbf {\bibinfo {volume} {58}},\ \bibinfo {pages} {e2022WR032963}}\BibitemShut {NoStop}%
\bibitem [{\citenamefont {Lucas}(1918)}]{Lucas1918}%
  \BibitemOpen
  \bibfield  {author} {\bibinfo {author} {\bibfnamefont {R.}~\bibnamefont {Lucas}},\ }\href@noop {} {\bibfield  {journal} {\bibinfo  {journal} {Kolloid-Z.}\ }\textbf {\bibinfo {volume} {23}},\ \bibinfo {pages} {15} (\bibinfo {year} {1918})}\BibitemShut {NoStop}%
\end{thebibliography}%

\end{document}